\documentclass[11pt]{article}

\usepackage[T1]{fontenc}
\usepackage{lmodern}
\usepackage{graphicx}
\usepackage{amsmath,amssymb}
\usepackage{caption}

\newcounter{extfig}
\renewcommand{\theextfig}{\arabic{extfig}}
\newcounter{exttab}

\usepackage{lineno}

\DeclareCaptionLabelFormat{boldpipe}{\textbf{Fig.\,#2\ |}}
\DeclareCaptionLabelFormat{boldpipetab}{\textbf{Tab.~#2\ |}}
\usepackage{siunitx}
\usepackage{booktabs}
\usepackage{multirow}

\usepackage[title]{appendix}

\usepackage{placeins}

\usepackage[numbers,sort&compress]{natbib}
\usepackage[hidelinks]{hyperref}

\usepackage[hidelinks]{hyperref}

\newif\ifdraft
\drafttrue   

\ifdraft
  \usepackage[dvipsnames]{xcolor}
  \usepackage[color=Plum!25]{todonotes}

  \usepackage[most]{tcolorbox}
  \newtcolorbox{mchbox}{
    enhanced,
    breakable,
    colback=Yellow!20,
    colframe=Yellow!20,
    boxrule=0pt,
    arc=1pt,
    left=2pt,right=2pt,top=1pt,bottom=1pt,
    boxsep=0pt,
  }

\else
  \usepackage{xcolor} 

  \newcommand{\todo}[2][]{}

\fi

\usepackage{titlesec}

\titleformat{\paragraph}
{\normalfont\bfseries}
{\theparagraph}{1em}{}

\titlespacing*{\paragraph}
{0pt}{1.5ex plus .2ex}{0.8ex}

\usepackage[margin=0.70in]{geometry}

\title{SI-traceable, packaged photonic thermometer}

\author{
Michal Chojnacky$^{1,\dagger,*}$,
CH. S. S Pavan Kumar$^{1,2,\dagger}$, Kevin O. Douglass$^{1}$,
Thinh Q. Bui$^{1}$, \\
Klaus Natorf Quelhas$^{1,3}$, Franklyn J. Quinlan$^{4}$, 
Alessandro Restelli$^{5}$, \\
\& Nikolai N. Klimov$^{1,*}$
}

\date{}

\newenvironment{DIFnomarkup}{}{}
\AtBeginDocument{%
  \ifdefined\DIFadd
    \renewcommand{\DIFadd}[1]{{\protect\color{blue}#1}}%
  \fi
}
\begin{document}

\maketitle

\vspace{-1.2em}
\begin{center}
\small
$^{1}$Sensor Science Division, National Institute of Standards and Technology (NIST), Gaithersburg, MD 20899, USA\\
$^{2}$Johns Hopkins University, Baltimore, MD 21218, USA\\
$^{3}$Theiss Research, La Jolla, CA 92037, USA\\
$^{4}$Time and Frequency Division, NIST, Boulder, CO 80305, USA\\
$^{5}$Joint Quantum Institute, University of Maryland, College Park, MD 20742, USA\\
$^{\dagger}$These authors contributed equally.\\
$^{*}$\text{Corresponding authors:} \texttt{nklimov@nist.gov}, \texttt{michalc@nist.gov}\\
\end{center}

\begin{abstract}
Photonic thermometry offers a promising alternative to resistance-based temperature sensing, yet practical implementations capable of SI-traceable measurements with millikelvin-level uncertainties remain limited. Here, we demonstrate a fully packaged silicon photonic thermometer, the Standard Photonic Thermometer (SPoT), designed for compatibility with established resistance thermometry infrastructure. Using four month of side-by-side measurements with a calibrated standard platinum resistance thermometer (SPRT) from \SIrange{10}{90}{\degreeCelsius}, we develop SI‑traceable SPoT calibration functions relating resonance frequency to temperature. Two independent interrogation methods, resonance scanning and offset-sideband locking, produce consistent calibration functions, with local temperature responsivities differing by no more than 0.08\% across the measured range. The SPoT resolves millikelvin-level temperature fluctuations over timescales from minutes to hours, and an uncertainty analysis of the SPoT device, interrogation systems, and temperature reference yields combined standard uncertainties ($k = 1$) of \SI{1.67}{\milli\kelvin} and \SI{2.61}{\milli\kelvin}, respectively. Resonance-scanning uncertainty is dominated by the reference temperature environment rather than the photonic sensor or readout system; offset-sideband locking introduces an additional frequency noise contribution. Compatibility with temperature scale-defining fixed-point cells provides a clear pathway to sub-millikelvin uncertainties, establishing SPoT as a competitive, SI-traceable approach for precision temperature metrology.
\end{abstract}


\section{Introduction}\label{sec:introduction}

Photonic thermometry has emerged as a compelling alternative to resistance-based temperature sensing, with advantages including compact sensor size, robustness to mechanical shock, immunity to electromagnetic interference, and compatibility with harsh environments 
\cite{
kersey_fiber-optic_1992, 
strekalov_temperature_2011, 
mihailov_fiber_2012, 
kucsko_nanometre-scale_2013, 
zhao_fiber-optic_2015,
xu_ultra-sensitive_2014,
klimov_-chip_2015-2,
klimov_-chip_2015, 
klimov_fabry-perrot_2015,
klimov_chip-packaged_2016-1,
kim_cascaded_2016,
klimov_towards_2018,
ahmed_assessing_2018,
amiri_high_2018,
ahmed_photonic_2019,
klimov_high-resolution_2021,
klimov_photonic_2026,
tadayon_wide-range_2022,
eisermann_photonic_2021,
dedyulin_practical_2023,
zhu_stability_2023,
kang_-chip_2018,
wang_-chip_2022,
wang_high-resolution_2023,
zhang_soliton_2023,
yamsiri_active_2024}.
Photonic thermometry platforms harness light-matter interactions to infer temperature through optical frequency metrology, enabling high measurement resolution and fast response times. These capabilities extend precision thermometry to demanding real‑world settings, including industrial monitoring \cite{sun_obe_optical_2019, ma_optical_2022, gritsenko_optical_2023}, pharmaceutical and medicine \cite{marsh-collings_inspiremed_2025, rohan_recent_2023, rao_-fiber_1997}, oil and gas \cite{tombez_methane_2017-1},  cryogenic systems \cite{you_chip-scale_2020, chen_ultralow-power_2023, hassan_sensitive_2024, li_waveguide-based_2021, chiuchiolo_fiber_2014, yang_future_2025}, aerospace \cite{wild_potential_2025,ferro_experimental_2023,gonzalez_del_val_flight_2024}, remote sensing \cite{xu_wireless_2018, hassan_sensitive_2024}, and quantum computing \cite{olivieri_integrated_2025}. 

Thermometers based on integrated photonic resonators mainly exploit the material thermo-optic effect to convert temperature changes into resonance-frequency shifts 
\cite{
xu_ultra-sensitive_2014,
klimov_-chip_2015-2,
klimov_-chip_2015,
klimov_fabry-perrot_2015,
klimov_chip-packaged_2016-1,
klimov_towards_2018,
ahmed_assessing_2018,
ahmed_photonic_2019,
klimov_high-resolution_2021,
klimov_photonic_2026,
tadayon_wide-range_2022,
dedyulin_practical_2023,
eisermann_photonic_2021,
wang_high-resolution_2023,
zhang_soliton_2023,
yamsiri_active_2024,
kang_-chip_2018,
zhu_stability_2023, 
kim_cascaded_2016,
amiri_high_2018,
wang_-chip_2022}. 
Photonic microresonators offer strong optical confinement and high quality factors, $Q$, defined as the ratio of the resonance frequency to its linewidth \cite{bogaerts_silicon_2012}. Their narrow optical resonances enable precise measurements of resonance frequency, supporting microkelvin-scale temperature resolution, while the compatibility of single-crystal silicon resonators with controlled, wafer-scale fabrication offers the prospect of reproducible device responses. When coupled with suitable packaging and characterization of material, cladding, and geometric effects, silicon photonic resonators could support stable, reproducible frequency–temperature reference functions needed for metrological applications. These characteristics position silicon microresonators as promising photonic alternatives to standard platinum resistance thermometers (SPRTs) \cite{price_platinum_1959, strouse_standard_2007} for disseminating the kelvin 
\cite{
klimov_-chip_2015-2,
klimov_-chip_2015,
klimov_fabry-perrot_2015,
klimov_chip-packaged_2016-1,
klimov_towards_2018,
ahmed_photonic_2019,
tadayon_wide-range_2022,
dedyulin_practical_2023,
eisermann_photonic_2021,
zhu_stability_2023,
xu_ultra-sensitive_2014,
kim_cascaded_2016,
amiri_high_2018}.

Achieving SI-traceable temperature measurements requires linking the thermometer output to the kelvin as defined by the Boltzmann constant \cite{machin_redefinition_2019}. While primary thermometry allows for direct realization of thermodynamic temperature, these methods are often too complex for routine use \cite{noauthor_si_2019}. Instead, the International Temperature Scale of 1990 (ITS‑90) provides a practical, globally-adopted framework for traceability \cite{preston-thomas_international_1990-1, noauthor_si_2019}, utilizing fixed‑point temperatures and interpolation instruments, most notably SPRTs, to achieve millikelvin‑level uncertainties over the range of \SIrange{13.8}{1234.93}{\kelvin} \cite{price_platinum_1959, strouse_standard_2007, pokhodun_guide_2021}. Any new thermometer intended for integration into this high-precision metrological framework must therefore demonstrate compatibility with the ITS‑90 and its associated uncertainty structure.

Efforts to characterize photonic thermometer frequency-to-temperature relations have reported progressively lower measurement uncertainties \cite{klimov_-chip_2015, klimov_towards_2018, eisermann_photonic_2021, dedyulin_practical_2023}. Multiple resonator interrogation methods have been explored, including swept-laser spectroscopy \cite{xu_ultra-sensitive_2014, klimov_-chip_2015, klimov_-chip_2015-2, klimov_chip-packaged_2016-1, klimov_towards_2018, dedyulin_packaging_2020, dedyulin_practical_2023, eisermann_photonic_2021, you_chip-scale_2020, walchli_photonic_2026}, side-of-fringe intensity detection \cite{xu_ultra-sensitive_2014, zhang_photonic_2020, wang_-chip_2022}, laser locking \cite{stern_ultra-precise_2017, zhu_stability_2023, wang_high-resolution_2023}, and comb-assisted frequency measurements \cite{fleisher_dual_2023, zhang_soliton_2023}. Advances in photonic chip packaging strategies support the development of field-deployable photonic thermometry systems \cite{klimov_chip-packaged_2016-1, klimov_towards_2018, dedyulin_packaging_2020, dedyulin_practical_2023, zhu_stability_2023, you_chip-scale_2020, wang_-chip_2022, xu_wireless_2018, walchli_photonic_2026, robinson_photonic_2026}. Despite these important advances, practical deployment of photonic thermometers in precision metrology remains limited by an absence of systems that combine robust packaging, compatibility with ITS-90 fixed point cells and other established thermometry infrastructure, reliable interrogation methods capable of SI‑traceable frequency‑to‑temperature conversion, and a quantitative uncertainty framework enabling direct comparison with traditional resistance thermometry. Platinum resistance thermometers routinely achieve millikelvin- and sub-millikelvin-level uncertainties in traceable, precision temperature measurement applications \cite{herman_its-90_2023}. Photonic thermometers must reach comparable performance to be considered viable replacements for state-of-the-art resistance-based methods. 

\begin{figure}[!t]
    \centering
    \includegraphics{ 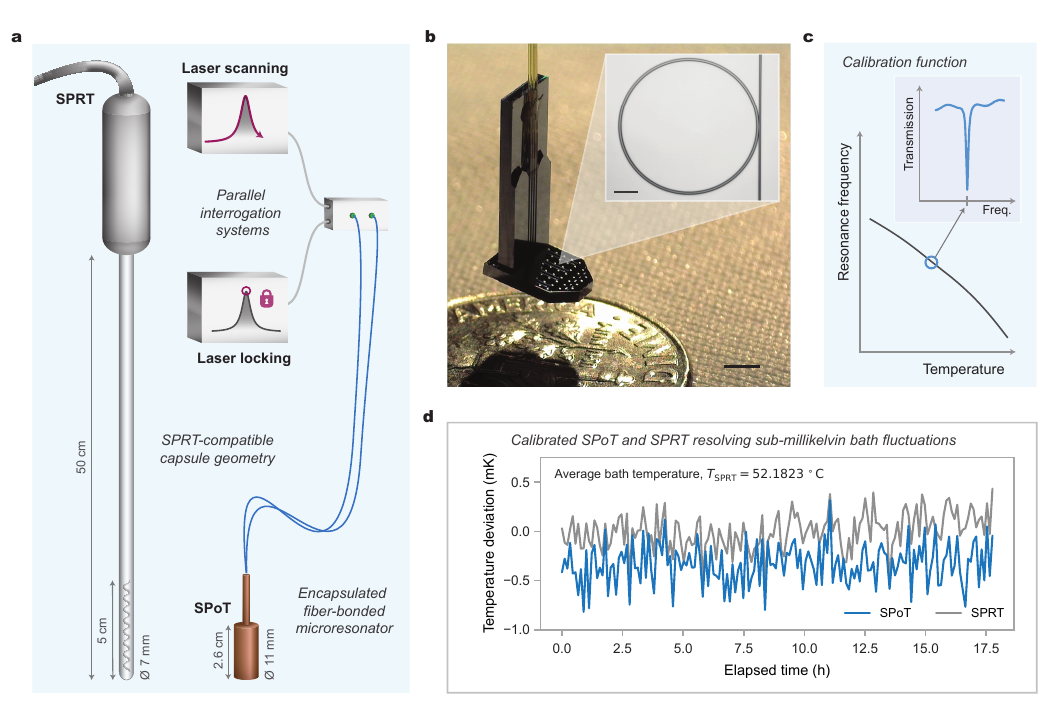}
    \caption{\label{fig:conceptual}
    \textbf{Packaged Standard Photonic Thermometer (SPoT) for SI-traceable, bath-limited thermometry.} 
    \textbf{a.}~A~schematic of standard platinum resistance thermometer (SPRT) next to the SPoT capsule device. The dimensions of the packaged, sealed, copper-encapsulated SPoT enable side-by-side comparison in traceable realizations of the SI-kelvin, including calibration baths and fixed point cells. Parallel laser interrogation systems (resonance peak scanning, offset-sideband locking) measure SPoT resonance frequency independently, enabling comparison of device-dependent effects.
    \textbf{b.} The SPoT chip with an optimally-coupled, permanently-bonded V-groove optical fiber array, prior to encapsulation. Zoom inset shows an optical image of the silicon microresonator SPoT sensor. The scale bars on the main image and the inset are \SI{2}{\milli\meter} and \SI{10}{\micro\meter}, respectively.   
    \textbf{c.} A schematic representation of an SI-traceable calibration function which links SPoT resonance frequency to temperature, derived from measurements over \SIrange{10}{90}{\degreeCelsius} with a combined standard uncertainty of \SI{1.67}{\milli\kelvin} ($k=1$). The open circle indicates the center of a SPoT resonance frequency at a constant temperature, and the inset shows the corresponding transmission spectrum. \textbf{d.} Simultaneous temperature measurements of SPoT, measured via resonance scanning interrogation, and a NIST-calibrated reference SPRT, immersed side by side in a liquid calibration bath maintained at a constant setpoint. SPoT and SPRT readings are plotted as the deviation from $\overline{T}_{\mathrm{SPRT}}=$~\SI{52.1823}{\degreeCelsius}, the average bath temperature recorded by the SPRT during the \SI{17.5}{\hour} measurement. Both sensors resolve comparable sub-millikelvin temperature fluctuations at equivalent averaging times ($\tau=$~\SI{96}{\second} shown here). Comparison measurement uncertainties underlying the calibration function development are limited by the stability of the bath.
    }
\end{figure}

Here, we address these remaining challenges by demonstrating a silicon photonic thermometer packaged in a miniature, hermetically-sealed capsule (\SI{11}{\milli\meter} OD, \SI{2.6}{\centi\meter} length) designed for direct use in SPRT‑based measurement environments, including thermometric baths and ITS‑90 fixed‑point cells (Fig.\,\ref{fig:conceptual}a). We report four months of side-by-side measurement of SPoT and a calibrated SPRT in a liquid temperature calibration bath over \SIrange{10}{90}{\degreeCelsius}. The SPoT was measured via two independent interrogation methods\,(Figs.\,\ref{fig:conceptual}a,c), resonance peak scanning and offset-sideband locking, providing an interrogation-independent assessment of device performance. These parallel readout approaches enable rapid temperature measurements with seconds-level interrogation along with long-term measurements spanning multiple days. 

We develop and validate SI-traceable calibration functions relating resonance frequency to temperature from the comparison measurements, in which the SPoT and SPRT resolve similar patterns of sub-millikelvin temperature variation across equivalent averaging times (Fig.\,\ref{fig:conceptual}d), with no appreciable drift between sensors. We characterize SPoT measurement stability over seconds to hours and its repeatability over the 4-month period. The local temperature responsivities of the independently-determined frequency-temperature calibration functions for the parallel interrogation methods agree to within 0.08\% across the measured range. A comprehensive uncertainty analysis yields combined standard uncertainties ($k=1$) of \SI{1.67}{\milli\kelvin} for resonance scanning and \SI{2.61}{\milli\kelvin} for offset-sideband locking. The resonance scanning measurement uncertainty is currently limited by the reference temperature environment rather than the photonic sensor or readout system, while an additional frequency noise component dominates the offset locking uncertainty. Compatibility with temperature‑scale‑defining fixed‑point cells provides a clear pathway to sub‑millikelvin uncertainties, establishing SPoT as a competitive, SI‑traceable approach for precision temperature metrology. 

\subsection{Photonic thermometer device}

The SPoT device consists of a silicon microring resonator fabricated on silicon-on-insulator (SOI) platform at the NIST Center for Nanoscale Science and Technology (CNST) NanoFab\textsuperscript{\S} and integrated into a fully hermetic, miniature capsule (Fig.\,\ref{fig:conceptual}; Extended Data Fig.\,\ref{fig:packaged_chip}; Methods: Secs.~\ref{subsec:device} and \ref{subsec:packaging}). On-chip integrated  microscale photonic sensor, packaged in the  \SI{26}{\milli\meter}-long, \SI{11}{\milli\meter}-outer-diameter miniature capsule, can be immersed directly in temperature environments used to define ITS-90, where SPRTs enable SI-traceability at the millikelvin level. The SPoT package geometry is compatible with standard thermometric drywells, liquid baths, and ITS-90 fixed-point cells, allowing side-by-side comparison with SPRTs without modification to existing infrastructure.

Light is coupled to the chip through permanently-bonded, V-groove optical fiber array with polarization-maintaining optical fibers aligned to surface grating couplers, ensuring high light-coupling efficiency and robust operation. The SPoT capsule is filled with argon gas to promote thermal uniformity and to avoid condensation at low temperatures, while the copper housing of the capsule provides high thermal conductivity and mechanical stability. This packaging approach enables the photonic resonator device to operate as a practical, field-deployable temperature sensor with the environmental robustness required for SI-traceable thermometry and for establishing accurate frequency–temperature calibration functions (see Methods: Secs.~\ref{subsec:device} and \ref{subsec:packaging}).

\subsection{Frequency interrogation}\label{subsec:interrogation}
We employed two independent frequency interrogation systems to track SPoT resonance frequency changes with temperature. Both systems used the same continuously tunable \SI{1550} {\nano\meter} telecom laser, operated at a nominal input power of \SI{250}{\nano\watt} to minimize self‑heating and power-induced peak distortion \cite{dickmann_heat_2021} while maintaining sufficient signal‑to‑noise for robust peak fitting and locking. Optical schematics for the two interrogation systems are shown in Extended~Data~Fig.\,\ref{fig:readouts} and described in Methods (Secs.~\ref{subsec:scanning} and \ref{subsec:locking}).

\begin{figure}[!t]
    \centering
    \includegraphics{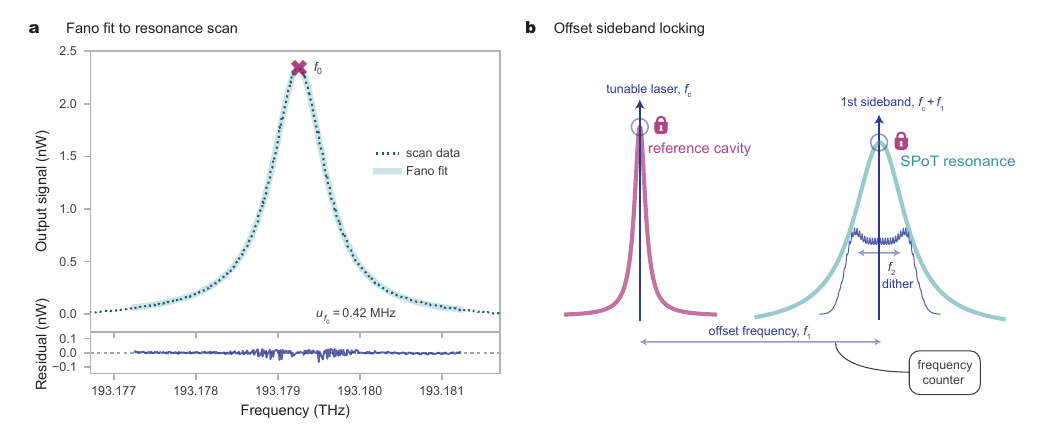}
    \caption{\label{fig:interrogation_concept}
    \textbf{Resonance frequency determination from two independent interrogation methods.}
    \textbf{a.} Example of a single resonance scan (dashed curve), where the output signal is baseline-subtracted and inverted such that the resonance appears as a peak. A Fano fit (shaded teal curve) to the inverted signal yields the center frequency $f_0$, with peak fitting error $u_{\,{f_0}}$. Fit residuals are shown in the lower panel.
    \textbf{b.} Offset-sideband locking concept. The carrier frequency of a tunable interrogation laser ($f_\mathrm{c}$) is locked to an ultra-stable reference cavity. A voltage-controlled oscillator (VCO) drives an electro-optic modulator (EOM) at a mean microwave frequency, $f_1$, generating optical sidebands centered at $f_\mathrm{c}\pm~f_1$. The VCO frequency is dithered at frequency $f_2$, and the transmitted SPoT signal is demodulated at the same frequency to generate an error signal. A servo uses this signal to adjust $f_1$, locking the upper sideband to  the SPoT resonance. A frequency counter reads the mean offset frequency $f_1$, providing a continuous readout of the SPoT resonance frequency, $f_0=f_c+f_1$.
    }
\end{figure}

In the resonance peak scanning approach (Fig.\,\ref{fig:interrogation_concept}a; Extended~Data~Fig.\,\ref{fig:readouts}a; Methods: Sec.\,\ref{subsec:scanning}), the laser frequency was swept across the SPoT resonance and the transmitted spectrum was recorded. Transmission scans were frequency-corrected and inverted in post-processing to facilitate robust lineshape fitting. A Fano model was then applied (Methods: Sec.\,\ref{subsec:scanning}) to determine the SPoT resonance frequency, $f_0$, for each scan (Fig.\,\ref{fig:interrogation_concept}a).

In the offset-sideband locking approach (Fig.\,\ref{fig:interrogation_concept}b; Extended~Data~Fig.\,\ref{fig:readouts}b; Methods: Sec.\,\ref{subsec:locking}), the carrier frequency $f_c$ of a tunable laser is locked to a cavity optical mode using the Pound-Drever-Hall (PDH) technique \cite{drever_laser_1983, black_introduction_2001}. A voltage‑controlled oscillator (VCO) drives an electro-optic modulator (EOM) at a microwave frequency $f_1$, producing an  upper sideband at $f_c~+~f_1$ that is tuned near the SPoT resonance $f_0$. The VCO frequency is dithered at $f_2=$~\SI{100}{\kilo\hertz}, and the transmitted SPoT signal is demodulated at the dither frequency to generate an error signal. A servo uses this error signal to adjust the mean VCO frequency $f_1$, locking the sideband to the center of the SPoT resonance. This scheme operates at the low optical powers required to minimize self‑heating in SPoT device. A frequency counter measures the microwave offset $f_1$, yielding a time series of the SPoT resonance frequency sampled at sub‑second intervals.

\subsection{Performance comparison with SPRT}\label{subsec:performance}
We performed a side-by-side comparison of SPoT and SPRT measurements under identical temperature conditions to evaluate relative performance, using repeated measurements in a liquid calibration bath at temperature setpoints ranging from \SIrange{10}{90}{\celsius} over a period of 4 months. We identified a target SPoT resonance near the center of the interrogation laser scan range (approximately \SI{1547}{\nano\meter} at room temperature). The resonance frequency shifts roughly \SI{800}{\giga\hertz} (\SI{6.5}{\nano\meter}) over the measured temperature range.

\subsubsection{Sensitivity and repeatability}\label{subsubsec:sensitivity}
While physical models describe mechanisms underlying microresonator temperature response \cite{ahmed_physics-based_2022, borghi_modeling_2021, novarese_study_2022, janz_measurement_2024}, predicting the response of a packaged photonic thermometer requires integrating these mechanisms with device-specific optical, thermal, and measurement effects that are difficult to quantify independently. We therefore develop empirical calibration functions for the packaged SPoT under the two independent interrogation methods reported here. Each dataset was processed separately, and a weighted quartic polynomial fit was computed to define a method-specific calibration function, $f(T)$, shown in Tab.\,\ref{tab:sensitivity} and plotted in Figs.\,\ref{fig:sensitivity_residuals}a,b. The weighting procedure equalized contributions from each temperature setpoint group, mitigated uneven data distribution, and down‑weighted outliers, and the polynomial order was selected by comparison with alternative fits (Methods Sec.~\ref{subsec:methods_data_processing}). The zoom insets near \SI{70}{\celsius} in Figs.\,\ref{fig:sensitivity_residuals}a,b show the granularity of the data used to compute $f(T)$. Different inset marker colors indicate different measurement runs, which can be alternatively visualized as time-series plots of SPRT and SPoT (frequency-converted) temperatures (Figs.\,\ref{fig:conceptual}d, \ref{fig:stability}). Here, a measurement run describes simultaneous SPoT and SPRT measurements collected using a single interrogation method at a fixed bath-temperature setpoint. A set of measurement runs, termed a ``trial'' was collected at each stabilized bath setpoint. Two or more non-consecutive trials were collected at each nominal bath setpoint to capture measurement repeatability over time.

The two interrogation methods yield closely agreeing frequency-temperature calibration functions over the full measured range. Defining their frequency separation as $\Delta f(T)=f_{\mathrm{scan}}(T)-f_{\mathrm{lock}}(T)$, the maximum absolute frequency separation over the measured temperature range is $\lvert\Delta f(T)\rvert_{\mathrm{max}}=$~\SI{48.3}{\mega\hertz} and occurs near \SI{60.9}{\degreeCelsius}. This corresponds to an equivalent temperature difference of approximately \SI{-4.74}{\milli\kelvin}. The local temperature responsivity, defined as $R_m(T)=\mathrm{d}f_m/\mathrm{d}T$ with $m$ indexing the interrogation method, was calculated from the analytical derivatives of each quartic calibration function. The relative scanning and locking responsivities differ by no more than 0.08\% across the measured \SIrange{10}{90}{\degreeCelsius} range. A detailed local comparison of the calibration functions and their responsivities is presented in Methods~\ref{subsubsec:cal-eqn-comparison} and Extended Data Fig.\,\ref{fig:local-differences}. The close agreement of the local responsivities suggests a temperature-dependent response predominantly determined by the SPoT sensor, while the frequency separation between calibration functions may reflect interrogation-dependent frequency offsets or other systematic effects.

\providecommand{\qindent}{\hspace{1.2em}}

\begin{table}[!t]
\caption{
\label{tab:sensitivity}
\textbf{~Calibration-function coefficients, uncertainties, and fit statistics for the resonance-scanning and offset-sideband-locking interrogation methods.}
Quartic polynomial frequency--temperature calibration functions of the form
$f(T)=a_0+a_1T+a_2T^2+a_3T^3+a_4T^4$ were independently obtained from resonance-scanning and offset-sideband-locking measurements.
The table lists the fitted coefficients $a_k$ with their standard errors in parentheses, together with the reduced goodness-of-fit chi-square $\chi^2_{\nu,\mathrm{GOF}}$ and the weighted and unweighted root-mean-square residuals.
}
\centering

\begin{tabular*}{\textwidth}{@{\extracolsep{\fill}} l r r l @{}}
\toprule
Quantity & Resonance scanning & Offset-sideband locking & Units \\
\midrule
\multicolumn{4}{@{}l}{\textit{Calibration function coefficients}}\\
\qindent $a_4$ & $-6.3(1.1)\times 10^{-11}$ & $-9.19(81)\times 10^{-11}$ & THz / $^\circ$C$^4$ \\
\qindent $a_3$ & $2.57(24)\times 10^{-8}$ & $3.30(17)\times 10^{-8}$ & THz / $^\circ$C$^3$ \\
\qindent $a_2$ & $-9.44(18)\times 10^{-6}$ & $-1.004(13)\times 10^{-5}$ & THz / $^\circ$C$^2$ \\
\qindent $a_1$ & $-9.2791(51)\times 10^{-3}$ & $-9.2616(36)\times 10^{-3}$ & THz / $^\circ$C \\
\qindent $a_0$ & $193.982722(47)$ & $193.982568(35)$ & THz \\
\addlinespace
\multicolumn{4}{@{}l}{\textit{Fit statistics}}\\
\qindent $\chi^2_{\nu,\mathrm{GOF}}$ & 1.33 & 1.57 & --- \\
\qindent Weighted RMSE & 13.3 & 17.9 & MHz \\
\qindent Unweighted RMSE & 17.3 & 31.5 & MHz \\
\bottomrule
\end{tabular*}
\end{table}

\subsubsection{Stability}\label{subsubsec:stability}

\begin{figure}[!t]
    \centering
    \includegraphics{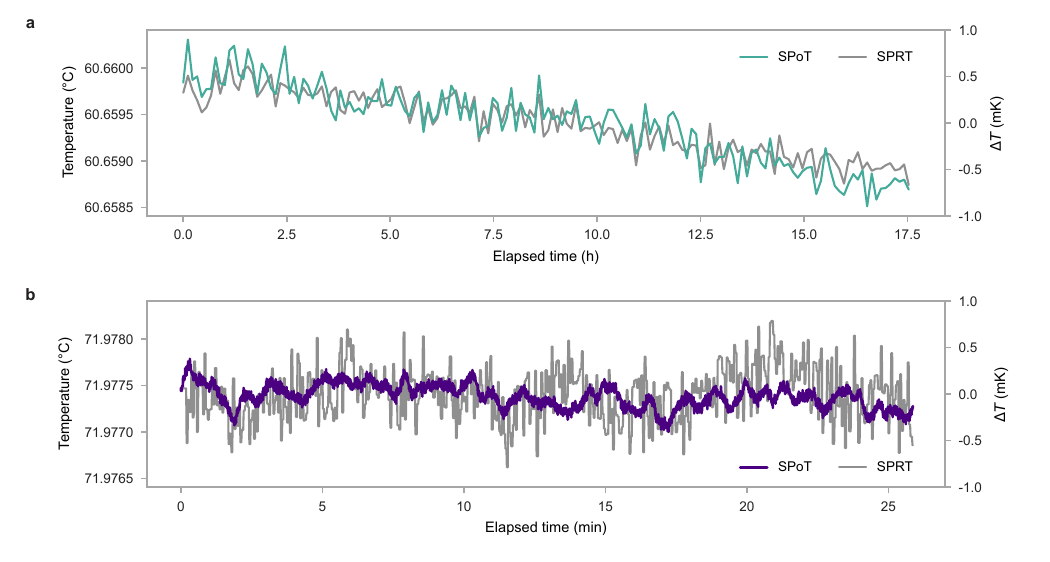}
    \caption{\label{fig:stability}
    \textbf{SPoT temperature measurement stability using two interrogation methods at different time scales.}
    \textbf{a.}~Resonance peak scanning measurements of SPoT (teal) and SPRT (gray) temperature in a liquid bath set to approximately \SI{61}{\celsius}. Both sensors resolve sub-millikelvin bath temperature fluctuations and slow drift over \SI{17.5}{\hour} at a minutes-level interrogation rate. {\textbf{b}.}~Offset-sideband locking measurements of SPoT (purple) and SPRT (gray) temperature in a liquid bath set to approximately \SI{72}{\celsius}. Both sensors resolve sub-millikelvin bath fluctuations over \SI{26.5}{\minute} at a seconds-level interrogation rate, with reduced SPoT response amplitude due to a thermal-response mismatch between the sensors.
    }
\end{figure}

\begin{figure}[!t]
    \centering
    \includegraphics{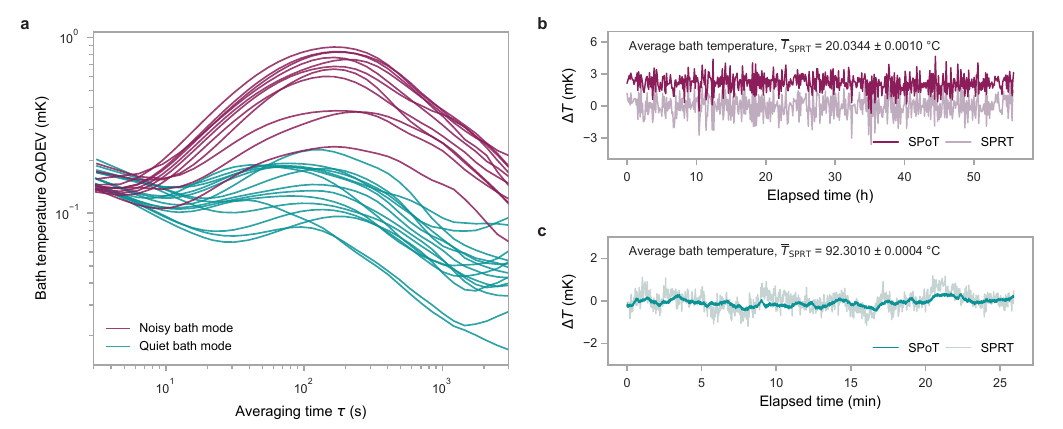}
    \refstepcounter{extfig}
    \label{fig:bath_noise}
    \caption*{
    \textbf{Extended Data Fig.\,\theextfig~|~Bath temperature stability modes and corresponding SPoT and SPRT temperature measurements.} \textbf{a.}~Overlapping Allan deviation (OADEV) of bath temperature computed from continuous SPRT measurements during each resonance scanning trial. Each trace shows OADEV as a function of averaging time $\tau$, with the value at $\tau=$~\SI{96}{\second} used to define the bath instability, $u_{\mathrm{bath}}(\tau)$. Traces are grouped by bath operational mode, labeled as `noisy' (compressor always on) and `quiet' (feedback-based compressor cycling), revealing a clear separation in stability between the two modes. \textbf{b.}~SPoT temperature (dark red) measured via resonance-scanning interrogation with simultaneously measured SPRT temperature (light red) in a liquid bath running in a noisy regime with set temperature $\approx$~\SI{20}{\celsius} over \SI{55}{\hour}. The SPRT records peak-to-peak bath fluctuations of \SI{7.5}{\milli\kelvin}, while the SPoT records peak-to-peak fluctuations of \SI{5.4}{\milli\kelvin}. ~\textbf{c.}~SPoT temperature (dark teal) measured via offset-sideband locking interrogation with simultaneously measured SPRT temperature (light teal) in a liquid bath running in a quiet regime with set temperature $\approx$~\SI{92}{\celsius} over \SI{26.5}{\minute}. The SPRT records peak-to-peak bath fluctuations of \SI{2.4}{\milli\kelvin}, while the SPoT records peak-to-peak fluctuations of \SI{0.8}{\milli\kelvin}. The reduced SPoT amplitude is attributed to thermal response mismatch arising from the immersion configuration: SPoT capsule was housed in a protective glass tube, whereas the SPRT was directly immersed in the bath. The effect 
       
    }
\end{figure}

Applying the frequency-temperature calibration functions to individual measurement runs yields temperature time series for direct comparison of the SPoT and SPRT responses (Fig.\,\ref{fig:stability}; additional examples in Extended~Data~Figs.\,\ref{fig:bath_noise}b,c). In the \SI{61}{\degreeCelsius} resonance-scanning run (Fig.\,\ref{fig:stability}a), both sensors detect sub-millikelvin temperature fluctuations over \SI{17.5}{\hour}, including a gradual \SI{1}{\milli\kelvin}-level drift, with no resolvable drift between sensors. At \SI{20}{\degreeCelsius} (Extended~Data~Fig.\,\ref{fig:bath_noise}b), both sensors resolve sub-millikelvin bath fluctuations over \SI{55}{\hour} at a minutes-level interrogation rate, with peak-to-peak variations of \SI{7.5}{\milli\kelvin} for the SPRT and \SI{5.4}{\milli\kelvin} for the SPoT. In example offset locking runs, both sensors resolve sub-millikelvin temperature fluctuations over \SI{26.5}{\minute} at a seconds-level interrogation rate, with peak-to-peak variations of \SI{1.6}{\milli\kelvin} (SPRT) and \SI{0.8}{\milli\kelvin} (SPoT) at \SI{72}{\degreeCelsius} (Fig.\,\ref{fig:stability}b), and \SI{2.4}{\milli\kelvin} (SPRT) and \SI{0.8}{\milli\kelvin} (SPoT) at \SI{92}{\degreeCelsius} (Extended~Data~Fig.\,\ref{fig:bath_noise}c). 

The reduced SPoT amplitude relative to the SPRT measurements is attributed to a difference in thermal response between the two measurement configurations: the SPoT capsule was housed in a protective glass tube, while the SPRT was directly immersed in the bath. The thermal-response mismatch is more apparent in the locking data, where we see a two-to-threefold reduction in the SPoT response amplitude relative to the SPRT. In the locking plots, raw SPRT samples are plotted alongside SPoT measurements acquired with corresponding seconds-level frequency interrogation per each data point. By contrast, in the resonance scanning plots, SPRT data are averaged over each \SI{1.6}{\minute}-long scan window to ensure equivalent sensor interrogation rates. The resultant smoothing of the SPRT data makes the thermal response mismatch effect less apparent in the resonance scanning plots. Setup effects notwithstanding, these calibrated time series demonstrate stable SPoT temperature measurement in two measurement regimes: offset-sideband laser locking -- with seconds-level interrogation (per each data point) over \SI{26.5}{\minute} acquisition times, and resonance frequency scanning -- with minutes-level interrogation (per each data point) for periods as long as \SI{55}{\hour}. In both regimes, the SPoT and SPRT resolve similar patterns of sub-millikelvin temperature variation at equivalent averaging times.

\begin{figure}[!t]
    \centering
    \includegraphics{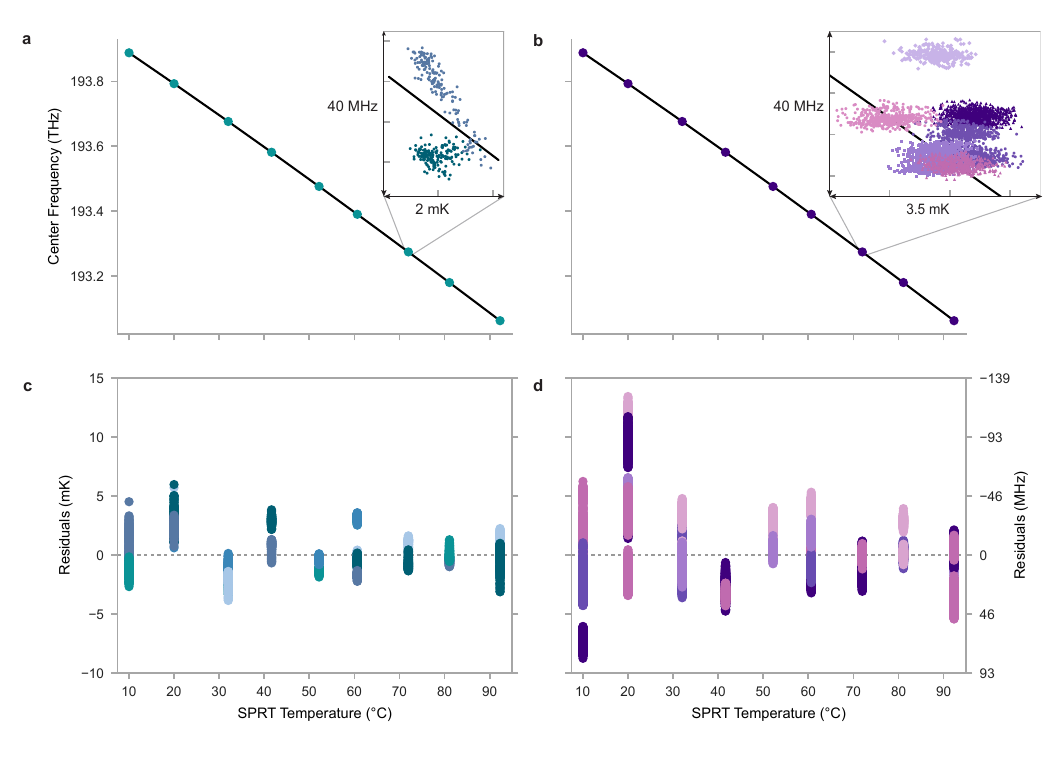}
    \caption{\label{fig:sensitivity_residuals}
    \textbf{SPoT calibration functions and residuals for two independent interrogation methods.}
    \textbf{a,b.} Mean resonance frequency measured at different temperatures for resonance peak scanning (\textbf{a}, teal) and offset-sideband locking (\textbf{b}, purple). Black curves corresponds to frequency–temperature calibration functions, obtained from weighted quartic polynomial fits (Tab.\,\ref{tab:sensitivity}). Insets show zoomed views of the \SI{70}{\celsius} temperature groups; marker colors indicate different trials (non-sequential groups of measurement runs), and in \textbf{b}, marker style and shade denote separate runs (data taken sequentially at a single set point of the bath) within each trial.
    \textbf{c,d.} Residuals, defined as $r(T) = f_{\mathrm{meas}}(T)-f_{\mathrm{fit}}(T)$, for resonance peak scanning (\textbf{c}) and offset-sideband locking (\textbf{d}) data, shown in mK (left axis) and MHz (right axis). Residuals are plotted in both mK (left axis) and MHz (right axis). 
    }    
\end{figure}

Larger, within-run bath temperature variations observed at lower temperature setpoints are attributed to differences in bath operating modes, which contributes to increased measurement noise at setpoints below \SI{40}{\degreeCelsius} (Sec.~\ref{subsubsec:methods_temp_env_unc}). Small offsets between SPoT- and SPRT-derived temperatures are consistent with residual errors in the fitted frequency-temperature calibration functions in Figs.\,\ref{fig:sensitivity_residuals}c,d.

\subsection{Measurement uncertainty}\label{subsec:errors}

\subsubsection{Measurement uncertainty budget for SPoT frequency-temperature calibration}\label{subsubsec:uncertaintybudget}

Uncertainties in the measurements used to determine the SPoT frequency-temperature calibration functions are evaluated by treating the reference temperature measurement and SPoT measurement contributions separately, then combining them in quadrature to obtain the total standard uncertainty for each interrogation method. Reference temperature measurement contributions arise from the comparison environment, specifically the liquid bath, the temperature measurement system, and the calibrated SPRT used as the SI‑traceable reference. SPoT measurement contributions arise from the SPoT device, its setup in the liquid bath, and the specific interrogation architecture used to determine its resonance frequency. These contributions include a setup-induced thermal response mismatch, reference laser stability, wavemeter accuracy, peak‑fitting error (for resonance scanning), and offset‑sideband lock noise (for locking). 

For the resonance‑scanning method, the combined standard uncertainty of \SI{1.67}{\milli\kelvin} ($k=1$) is dominated by temperature measurement noise associated with the reference measurements, rather than frequency measurement limitations intrinsic to the SPoT setup. For the offset‑sideband locking method, the combined standard uncertainty of \SI{2.61}{\milli\kelvin} ($k=1$) is dominated by frequency noise associated with the offset‑lock interrogation, which exceeds the temperature measurement instabilities of the comparison setup. Table~\ref{tab:meas_unc_summary} summarizes all uncertainty components, grouped explicitly into reference temperature and SPoT measurement categories. The inverse responsivity $dT/df$ varies from \SI{0.106}{\milli\kelvin\per\mega\hertz} at \SI{10}{\degreeCelsius} to \SI{0.095}{\milli\kelvin\per\mega\hertz} at \SI{90}{\degreeCelsius} for both interrogation methods. Frequency uncertainties are converted to temperature-equivalent values using the approximation $\SI{1}{\mega\hertz}\approx\SI{0.1}{\milli\kelvin}$, which is exact near \SI{45}{\degreeCelsius} and deviates by at most $6\%$ over \SIrange{10}{90}{\degreeCelsius}.


\begin{DIFnomarkup}
\begin{table}[!t]
\centering
\caption{
\textbf{Summary of uncertainty contributions to the temperature and frequency measurements used to determine the SPoT frequency-temperature calibration functions.} Reference temperature uncertainties, arising from the liquid calibration bath, the temperature measurement system, and the calibrated SPRT, are reported separately from the SPoT measurement uncertainties associated with the setup and interrogation systems, including setup-induced thermal response mismatch. All entries are standard uncertainties ($k=1$). Frequency-domain contributions are converted to temperature-equivalent uncertainties using \SI{0.1}{\milli\kelvin\per\mega\hertz}. The combined reference temperature uncertainty and the combined SPoT measurement uncertainty are listed, along with the resulting total combined standard measurement uncertainty for each interrogation method.}
\label{tab:meas_unc_summary}
\begin{tabular}{p{9.2cm} S[table-format=1.3] S[table-format=1.3]}
\toprule
\multicolumn{1}{l}{Source of uncertainty} & \multicolumn{2}{c}{Standard uncertainty, mK} \\
\midrule
\addlinespace[6pt]
\textsc{Reference temperature uncertainties} & {} & {} \\
\addlinespace[4pt]
\quad \textit{Reference SPRT} & {} & {} \\
\quad \quad SPRT calibration & {} & 0.18 \\
\quad \quad SPRT stability & {} & 0.29 \\
\quad \quad SPRT drift & {} & 0.75 \\
\addlinespace[2pt]
\quad \quad \textbf{\boldmath$u_{\mathrm{c,SPRT}}$} & {} & {\textbf{0.82}} \\
\addlinespace[4pt]
\quad \textit{Temperature measurement system} & {} & {} \\
\quad \quad Resistance bridge ratio accuracy & {} & 0.06 \\
\quad \quad Reference resistor stability & {} & 0.12 \\
\addlinespace[2pt]
\quad \quad \textbf{\boldmath$u_{\mathrm{c,Tmeas}}$} & {} & {\textbf{0.13}} \\
\addlinespace[4pt]
\quad \textit{Calibration bath} & {} & {} \\
\quad \quad Liquid bath temmperature stability & {} & 0.82 \\
\quad \quad Liquid bath temperature uniformity & {} & 0.87 \\
\addlinespace[2pt]
\quad \quad \textbf{\boldmath$u_{\mathrm{c,bath}}$} & {} & {\textbf{1.19}} \\
\addlinespace[6pt]
\textbf{Combined reference uncertainty, {\boldmath$u_{\mathrm{c,ref}}$}} & {} & {\textbf{1.46}} \\
\midrule
\addlinespace[6pt]
\textsc{SPoT measurement uncertainties} & \multicolumn{1}{c}{\textit{Scanning}} & \multicolumn{1}{c}{\textit{Locking}} \\
\addlinespace[4pt]
\quad Setup-induced thermal response mismatch & 0.55 & 0.55 \\
\quad SPoT power dependence & 0.01 & 0.01 \\
\quad Reference laser stability & 0.11 & 0.11 \\
\quad Reference laser absolute frequency & 0.60 & 0.60 \\
\quad Wavemeter resolution & 0.06 & 0.06 \\
\quad Peak fitting error & 0.10 & {} \\
\quad Frequency counter & {} & {\makebox[0pt][r]{<\,}0.001} \\
\quad SPoT frequency measurement stability & {} & 0.02 \\
\quad Offset lock frequency stability & {} & 2.00 \\
\addlinespace[6pt]
\textbf{Combined SPoT uncertainty, {\boldmath$u_{\mathrm{c,SPoT}}$}} & {\textbf{0.83}} & {\textbf{2.16}} \\
\midrule
\addlinespace[6pt]
\textbf{Total combined uncertainty, $k=1$} & {\textbf{1.67}} & {\textbf{2.61}} \\
\bottomrule
\end{tabular}\par
\end{table}
\end{DIFnomarkup}

\subsubsection{Reference temperature measurement uncertainties}\label{temp_unc}
Reference temperature measurement uncertainties reflect limitations of the comparison environment and the SI‑traceable reference thermometer used to establish the SPoT calibration functions. The NIST‑calibrated SPRT contributes a combined standard uncertainty of $u_{c\mathrm{,SPRT}}=$~\SI{0.82}{\milli\kelvin}, dominated by drift in its water triple‑point resistance over the 4‑month study, with smaller contributions from calibration and short‑term stability. This drift contributes to the trial-to-trial variation in the calibration function fit residuals. Additional temperature measurement uncertainties arise from the resistance‑bridge system used to read the SPRT, including bridge ratio accuracy and reference‑resistor stability, which together contribute \SI{0.13}{\milli\kelvin}. 

Bath‑related effects dominate the temperature measurement uncertainty. The bath stability contribution is estimated from the maximum SPRT temperature instability, defined as the peak overlapping Allan deviation at integration time $\tau\approx$~\SI{100}{\second} (Extended Data Fig.\,\ref{fig:bath_noise}a). Two operating regimes are observed: a noisier, compressor‑driven mode at lower temperatures with larger short‑term temperature fluctuations, and a quieter heater‑stabilized mode at higher temperatures with reduced noise (Methods:~Sec.~\ref{subsubsec:methods_temp_env_unc}; Extended Data Fig.\,\ref{fig:bath_noise}). The corresponding stability uncertainties are \SI{0.82}{\milli\kelvin} and \SI{0.22}{\milli\kelvin}, respectively, where we select the larger, noisy regime value as a conservative estimate. The within-trial spreads in Fig.\,\ref{fig:sensitivity_residuals} are consistent with this dual-mode behavior, with the largest spreads observed in noisy-mode trials at \SI{10}{\degreeCelsius} and \SI{20}{\degreeCelsius}.

Combining reference temperature contributions yields a total standard uncertainty $u_{\mathrm{c},T}$ of approximately \SI{1.46}{\milli\kelvin}, which dominates the measurement uncertainty for the resonance‑scanning method.

\subsubsection{SPoT measurement uncertainties}\label{freq_unc}
SPoT measurement uncertainties capture contributions intrinsic to the SPoT device, its setup in the comparison environment, and the interrogation architecture used to determine its resonance frequency.
Under seconds-scale interrogation, the SPoT response to bath fluctuations is reduced by up to a factor of three relative to the SPRT response due to differences in sensor immersion setup (Sec.~\ref{subsubsec:stability}, Fig.\,\ref{fig:stability}b and Extended~Data~Fig.\,\ref{fig:bath_noise}c). Although the effect is more pronounced in the offset lock data, we assign a conservative setup-induced thermal response mismatch uncertainty of $\frac{2}{3}u_{\mathrm{bath}}(\tau)$ to both data sets (Tab.\,\ref{tab:meas_unc_summary}).

Device self-heating and other nonlinear power dependent effects for the input powers used in the present work contribute a negligible standard uncertainty of \SI{0.01}{\milli\kelvin}. Extended Data Fig.\,\ref{fig:OL_adev_powerdep}b shows SPoT power dependence over \SI{25}{\nano\watt} to \SI{194}{\micro\watt}, where the zoom inset covers the relevant range of the present work ($P_{\mathrm{in}}\approx$~\SI{250}{nW}). Absolute frequency‑axis determination relies on a wavemeter calibrated to an acetylene‑stabilized reference laser, and the combined uncertainty is \SI{0.61}{\milli\kelvin} for both interrogation methods. For resonance scanning, a conservative \SI{1}{\mega\hertz} peak‑fitting uncertainty (equivalent to $\approx$~\SI{0.1}{\milli\kelvin}) is included to account for residual errors in determining the resonance center frequency from Fano fits. These contributions yield a combined standard SPoT measurement uncertainty of $u_{\mathrm{c},\mathrm{SPoT}}=$ \SI{0.83}{\milli\kelvin} for the resonance-scanning measurements of the SPoT, substantially smaller than the reference temperature uncertainty ($u_{\mathrm{c},\mathrm{ref}}=$ \SI{1.46}{\milli\kelvin}).

In contrast, the offset‑locking method is limited by lock frequency noise around the measured offset frequency, which contributes a dominant \SI{2.00}{\milli\kelvin} uncertainty proportional to the SPoT resonance linewidth, in addition to the frequency-axis and setup related uncertainties. The intrinsic frequency stability of the lock, estimated from the Allan deviation of offset‑locked time‑series frequency data with a base sampling interval of $\tau_0 = \SI{0.01}{\second}$ (Extended Data Fig.\,\ref{fig:OL_adev_powerdep}a), contributes only \SI{0.2}{\mega\hertz} (\SI{0.02}{\milli\kelvin}) at $\tau = \SI{1}{\second}$ and is therefore negligible. Together, the SPoT device and locking interrogation system terms result in a combined standard measurement uncertainty of $u_{\mathrm{c},\mathrm{SPoT}}=$ \SI{2.16}{\milli\kelvin} for the offset‑locking measurements of the SPoT.


\section{Discussion}\label{discussion}
We demonstrated an SI-traceable, packaged photonic thermometer in an SPRT-compatible form factor that provides consistent temperature measurements using two independent interrogation methods. In side-by-side measurements of SPoT and a calibrated SPRT over \SIrange{10}{90}{\degreeCelsius}, both sensors resolve similar patterns of sub-millikelvin temperature variation at equivalent averaging times. The SPoT system is stable across seconds to hours, exhibiting no resolvable drift relative to the SPRT. For each interrogation method, we established an SI-traceable calibration function relating SPoT resonance frequency to temperature, with standard uncertainties ($k=1$) of \SI{1.67}{\milli\kelvin} for the resonance scanning measurements, and \SI{2.61}{\milli\kelvin} for the offset-sideband locking measurements. These results represent a significant advance over prior demonstrations of packaged photonic thermometers, including a \SI{9.2}{\milli\kelvin} standard uncertainty reported in \cite{dedyulin_practical_2023}. Our independently-estimated uncertainties are comparable in magnitude to the unweighted, temperature-equivalent RMSEs of \SI{1.73}{\milli\kelvin} (resonance scanning) and \SI{3.15}{\milli\kelvin} (offset-sideband locking), which characterize the agreement of unweighted calibration run-means with their respective calibration functions.

Our uncertainty analysis identifies the dominant contributors to the measurements and clarifies the current performance limits. For the resonance peak scanning method, the combined standard uncertainty is limited by the measurement environment, not the photonic device or frequency measurement system -- specifically bath stability, bath uniformity, and drift of the calibrated SPRT. The magnitude of these contributions varies with bath operating mode, with compressor‑driven operation at lower temperatures producing larger short‑term fluctuations than the quieter, heater‑stabilized mode at higher temperatures. Similar trends appear in the offset-sideband locking data, though with a larger overall spread due to additional noise from the locking system. The offset‑lock uncertainty is dominated by interrogation‑noise proportional to the SPoT resonance linewidth, whereas the intrinsic frequency stability of the lock is negligible by comparison. Thermal response mismatch arising from a glass protection tube used with the SPoT contributes an additional thermal mismatch uncertainty. While we have categorized this contribution as a SPoT measurement uncertainty, our definition links its magnitude the bath instability ($u_{\mathrm{lag}}=\frac{2}{3}u_{\mathrm{bath}}(\tau)$). Therefore, even without modifying the glass tube setup, moving to a quieter reference temperature environment will reduce the magnitude of its effect.  

These results highlight clear pathways for improvement. In contrast to previous packaged photonic thermometer demonstrations \cite{dedyulin_practical_2023}, the encapsulated SPoT sensor is fully compatible with ITS‑90 fixed‑point cell infrastructure. Replacing the liquid bath and reference SPRT with scale‑defining fixed points is expected to reduce temperature measurement uncertainties by an order of magnitude. Based on the frequency measurement performance demonstrated here, sub‑millikelvin uncertainties are achievable without modification to the resonance scanning interrogation system. In particular, a standard measurement uncertainty of \SI{0.62}{\milli\kelvin} ($k=1$) for the SPoT evaluated in the water triple point (\SI{0.01}{\degreeCelsius}) and the gallium melting point (\SI{29.7646}{\degreeCelsius}) is within reach. Extending the range to include additional fixed points from the mercury triple point (\SI{-38.8344}{\degreeCelsius}) to the tin freezing point (\SI{231.928}{\degreeCelsius}) yields a projected standard uncertainty of \SI{0.66}{\milli\kelvin}. These conservative estimates are comparable to uncertainties achievable with SPRTs and fixed-point cells \cite{herman_its-90_2023}.

The resonance peak scanning method currently represents the more promising interrogation approach for laboratory-deployable systems, yielding a combined standard uncertainty ($k=1$) of \SI{0.62}{\milli\kelvin} for SPoT resonance scanning measurements independent from the reference environment and correlated setup-induced thermal response mismatch. Prior demonstrations of resonance scanning interrogation have assigned resonance frequencies based on the resonance transmission minimum \cite{dedyulin_practical_2023}, or from Gaussian \cite{dedyulin_packaging_2020, walchli_photonic_2026} and Lorentzian fits \cite{eisermann_photonic_2021, fleisher_dual_2023}. Our approach refines the resonance frequency determination with an optimized Fano lineshape fitting routine to mitigate influences of peak asymmetry and wavelength-dependent background oscillations. Absolute frequency traceability is provided via wavemeter calibration to an acetylene-stabilized reference laser before and after each scanning run, with a temperature-equivalent measurement resolution of \SI{60}{\micro\kelvin}. Our resonance scanning data show stable operation and no resolvable drift relative to simultaneous SPRT measurements over multiple days, and peak-to-peak, point-level residual scatter within $\pm$~\SI{5.5}{\milli\kelvin} across four months of data collection. Further improvements may be accessed through optimized resonator design (e.g., higher $Q$, reduced light back-scattering, and larger extinction ratio), fitting procedure refinement, and improved control of environmental and packaging-related effects. While the current implementation relies on a bench top scanning laser, ongoing work is exploring compact and robust alternatives.

The offset-sideband locking method also offers advantages for compact implementations, including the use of a portable, cavity-based frequency reference, and enables rapid, sub-second interrogation rates. However, its performance is limited by the signal-to-noise ratio (SNR) of the offset locking error signal, which is proportional to its slope. Here, a sideband of the cavity-stabilized laser is dither-locked to the relatively broad SPoT resonance (linewidth $\approx$~\SI{750}{\mega\hertz}), producing a shallow error signal with a shallow slope. Direct, laser-to-resonator PDH locking has been demonstrated in silicon \cite{zhu_stability_2023} and silicon nitride \cite{wang_high-resolution_2023}. Reconfiguring our setup to lock the laser directly to the SPoT and using a sideband to lock to the narrow reference cavity (linewidth $\approx$~\SI{40}{\kilo\hertz}) could significantly reduce the lock frequency noise, which scales as $1/$slope. Utilizing a higher-$Q$ silicon photonic resonator could similarly reduce the lock noise by increasing the slope and SNR of the error signal. Additional optimization pathways include increasing the modulation frequency to expand the locking bandwidth, which is currently limited to approximately \SI{25}{\kilo\hertz} under a \SI{100}{\kilo\hertz} VCO frequency modulation. Improved thermal stabilization of EO modulators used in the lock loops would also limit drift, which may have contributed to run-to-run lock variability in data shown here.

The two interrogation methods reproduce nearly the same temperature-dependent response, with local responsivities differing by no more than 0.08\% across the measured temperature range. A measurable local frequency separation nevertheless remains between the calibration functions, with temperature-equivalent differences $\lvert \Delta T \rvert$ across the nominal temperature groups ranging from \SIrange{0.8}{4.7}{\milli\kelvin} (Extended Data Fig.~\ref{fig:local-differences}). These offsets may reflect interrogation-dependent systematic effects together with differences in sampling, averaging, and weighting of measurements affected by reference temperature variability, and cannot be separated conclusively from the present dataset. We therefore prioritize the optimization pathways identified by the uncertainty analysis, including fixed-point cell measurements, enhanced resonator design and packaging, and alternative locking configurations for reduced locking frequency. Any remaining separation between the calibration functions may be characterized more precisely under more controlled measurement conditions.

Along with improved measurement accuracy, characterization of the temperature-frequency relationship over an expanded range will be critical to future adoption of photonic thermometry systems by ITS-90 calibration environments. The SPoT capsule and packaging presented here is rated for temperatures from approximately \SIrange{-185}{350}{\degreeCelsius}. The lower end of this range is currently limited by the use of argon as the SPoT capsule fill gas, which condenses at \SI{-185.848}{\degreeCelsius}, however, this limit could easily be circumvented with the use of helium exchange gas. The upper end of the range is prescribed by the epoxy used to bond the fiber V-groove array to the silicon chip and the polyamide coating on the fibers. Hydrogen catalysis bonding has been demonstrated as a viable alternative to epoxy-based chip packaging for application to extreme environments, including prolonged exposure to temperatures up to \SI{700}{\degreeCelsius} \cite{robinson_photonic_2026}. In addition, metal-coated fibers in place of polyamide would support long term use at temperatures up to \SI{700}{\degreeCelsius}.


Accurate, validated reference functions are critical for the adoption of photonic thermometry. Without reliable conversion from resonance frequency to temperature, such systems remain limited to proof-of-concept demonstrations. The frequency-temperature calibration functions shown in Tab.\,\ref{tab:sensitivity} and plotted in Figs.\,\ref{fig:sensitivity_residuals}a,b establish a critical step toward a universal SPoT reference function, analogous to the SPRT resistance–temperature relations defined in the ITS-90. Unlike resistance thermometers, which require frequent device-level recalibration due to drift from mechanical and thermal strain, the rigid, monolithic structure of single-crystal silicon and the reproducibility of photonic device fabrication suggest the potential for reduced recalibration requirements.


Regional calibration facilities that disseminate the kelvin using SPRTs or industrial platinum resistance thermometers typically report uncertainties on the order of $\pm$\SI{10}{\milli\kelvin} \cite{nvlap_national_nodate, pearce_guide_2021}. The \SI{1.67}{\milli\kelvin} ($k=1$) combined standard uncertainty achieved with resonance scanning demonstrates that SPoT exceeds this requirement across the tested temperature range. Moreover, the maximum equivalent temperature separation between the two independently derived calibration functions remains below \SI{10}{\milli\kelvin}, despite the interrogation-dependent systematic effects discussed above. These results demonstrate SI‑traceable performance with a clear pathway toward sub‑millikelvin uncertainties and broader practical deployment.


\section{Methods}\label{sec:methods}

\subsection{Photonic thermometer chip design and fabrication}\label{subsec:device}

The SPoT photonic thermometer was fabricated on a CMOS-compatible silicon photonic platform at the NIST Center for Nanoscale Science and Technology NanoFab cleanroom facility. The \SI{100}{\milli\meter} SOI wafer used for device fabrication features a \SI{220}{\nano\meter} thick silicon device layer, a \SI{2}{\micro\meter} thick buried silicon dioxide (BOX) layer, and a \SI{775}{\micro\meter} silicon wafer handle. Prior to device fabrication, we defined the fiducial alignment marks using stepper lithography and transferred into silicon using inductively coupled plasma reactive ion etching (ICP-RIE). We then diced the wafer into $(20\times20)\,\mathrm{mm}^2$  dies for subsequent processing. 

The device layout comprises a bus waveguide evanescently coupled to an all-pass microring resonator (Fig.\,\ref{fig:conceptual}b), with both input and output ports terminated with surface grating couplers \cite{ranno_integrated_2022-1}. The grating couplers in our SPoT device exhibit typical coupling losses of approximately $-4$\,dB per coupler in the telecom frequency range \cite{robinson_photonic_2026} and are spaced \SI{250}{\micro\meter} apart to match commercial V-groove fiber array pitch. Device patterning was performed using a two-step electron-beam lithography process: the grating couplers were defined in the first step, followed by the bus waveguide and microring in the second. After each lithography step, patterns were transferred into the silicon device layer using ICP RIE with SF$_{6}$:C$_{4}$F$_{8}$ chemistry. Grating couplers were partially etched to a depth of \SI{90}{\nano\meter}, while waveguides and resonators were fully etched through the \SI{220}{\nano\meter} silicon layer. Resist masks were removed after each etch using solvent cleaning followed by a Piranha clean. Once the SPoT pattern was defined, we deposited \SI{1800}{\nano\meter} thick silicon dioxide as a top cladding using plasma-enhanced chemical vapor deposition (PECVD) to ensure environmental stability.

Device optimization was performed by fixing the bus waveguide width at \SI{510}{\nano\meter} to ensure single mode TE operation at telecom wavelengths and maintaining a microring radius of \SI{27}{\micro\meter}. A systematic parameter sweep was conducted by varying the microring waveguide width (\SI{600}{\nano\meter} to \SI{900}{\nano\meter}) and coupling gap (\SI{130}{\nano\meter} to \SI{330}{\nano\meter}). Multiple copies of each design variant were patterned and etched simultaneously to ensure fabrication uniformity. The objective was to identify ring waveguide geometries supporting the fundamental TE mode while minimizing sidewall scattering losses to achieve high optical quality factor. Ring waveguide widths above \SI{720}{\nano\meter} supported higher order modes, and optimal coupling gaps were found to lie between \SI{250}{\nano\meter} and \SI{330}{\nano\meter}.

\subsection{Photonic chip packaging}\label{subsec:packaging}
\begin{figure}[!t]
    \centering
    \includegraphics[width=0.5\textwidth]{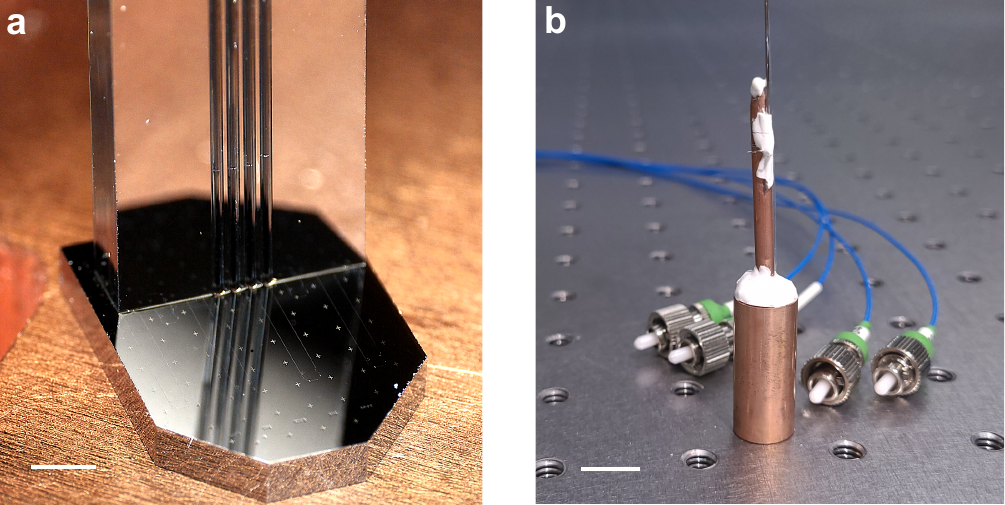}
    \refstepcounter{extfig}
    \label{fig:packaged_chip}
    \caption*{
    \textbf{Extended Data Fig.\,\theextfig~|~Packaged SPoT sensor.}
    \textbf{a.} Fiber-coupled SPoT chip with the V-groove optical fiber array is permanently bonded to the SOI chip. Scale bar is \SI{1}{\milli\meter}. 
    \textbf{b.} The fiber-coupled SPoT module with fiber-coupled chip sealed inside a miniature copper capsule. The scale bar is \SI{1}{\centi\meter}.
    }
\end{figure}

Following initial characterization, the device exhibiting the highest optical quality factor, $Q\approx~2.7\times10^{5}$, (with a corresponding waveguide width \SI{720}{\nano\meter} and a coupling gap \SI{330}{\nano\meter}) was selected for packaging. The corresponding $(4.5\times5.5)\,\mathrm{mm}^2$ sub-die was diced from the parent $(20\times20)\,\mathrm{mm}^2$  chip and fiber coupled using a commercial four channel V-groove fiber array (Figs.\,\ref{fig:conceptual}c, Extended Data Fig.\,\ref{fig:packaged_chip}a). Both the fiber facets and the V-groove end face were polished at an 8° angle to suppress back-reflection of light coupled into the photonic chip. We performed a fiber bonding using a home-built automated photonic chip interrogation and packaging station \cite{robinson_photonic_2026}. The packaging station includes several key components designed for precise chip handling and alignment: (a) a hexapod stage for six-degree-of-freedom chip positioning; (b) a Peltier module with an integrated miniature vacuum chuck and a thin-film resistor temperature sensor; (c) a five degree of freedom fiber array positioning module holding the V-groove via a secondary vacuum chuck; (d) a micro dispenser for controlled application of bonding agents; and (e) multi-angle digital imaging for alignment monitoring; and, (f) an optical interrogation setup for active alignment and rapid device characterization. 

During the alignment process, the V-groove fiber array was positioned $\approx$~\SI{500}{\micro\meter} above the chip surface. Coarse alignment was performed by manually adjusting the hexapod to bring the fiber facets within \SI{100}{\micro\meter} to \SI{200}{\micro\meter} of the chip’s grating couplers. A raster scan was then executed until the laser light coupled into the input port, propagated through the on chip waveguide, and was detected at the output port. Automated fine alignment was subsequently performed to maximize coupling efficiency. Once optimal alignment was achieved, a controlled droplet of thermal epoxy was dispensed at the interface and cured at \SI{60}{\degreeCelsius}  for \SI{2}{\hour}  to permanently secure the fiber array.

The fiber-coupled sub-die was then hermetically encapsulated in a miniature copper capsule (\SI{26}{\milli\meter} length, \SI{11}{\milli\meter} outer diameter) to provide mechanical stability, thermal uniformity, and environmental isolation (Extended Data Fig.\,\ref{fig:packaged_chip}b). Prior to sealing, the capsule was back-filled with ultra-high purity argon to mitigate oxidation, condensation, possible moisture adsorption, and refractive index drift at photonic interfaces. Hermeticity of the packaged SPoT capsule was verified using helium leak testing.

\subsection{Resonance-scanning interrogation}\label{subsec:scanning}
The resonance peak scanning system provides stable, repeatable temperature measurements by periodically sweeping a tunable laser across the SPoT resonance. The setup is shown in Extended~Data~Fig.\,\ref{fig:readouts}a. A continuously-tunable \SI{1550}{\nano\meter} interrogation laser is fiber-coupled to an isolator and 90:10 beam splitter; 10\% of transmitted light is connected to a wavemeter via an optical switch and 90\% of light is coupled to a polarization controller that is comprised of quarter- and half-wave plates. After passing through 50:50 beam splitter the light is coupled to SPoT and is then detected on a photodiode. An optical power meter measures the input optical power of light that is coupled to the SPoT. A second stabilized reference laser, locked to the P(16) transition of $^{13}\mathrm{C}_2\mathrm{H}_2$ at \SI{1542.38}{\nano\meter}, is connected to an optical switch and is used to periodically calibrate the wavemeter. During each scan, two \SI{20}{\giga\hertz} round-trip sweeps are recorded as a high-resolution transmission spectrum covering approximately 25~linewidths of the target resonance.

To extract the resonance frequency, we invert each transmission spectrum and fit it with a Fano lineshape, $S(f)$,
\begin{subequations}\label{eq:fano}
\begin{align}
S(f) &= A\left(1 - \frac{(\epsilon + q)^2}{1+\epsilon^2}\right) + c \\
\epsilon &= \frac{f-f_0}{\gamma_F}
\label{eq:fano:b}
\end{align}
\end{subequations}
where 
$A$ is a the peak amplitude, $\gamma_F$ is a half-width at half maximum (HWHM) linewidth ($\approx$~\SI{375}{\mega\hertz}), $f_0$ is the fitted resonance frequency, $q$ is asymmetry parameter, and $c$ is a constant background offset. Typical values of $|q| < 0.01$ account for the slight asymmetry of the resonance.  

The fit is restricted to a $\pm \SI{2}{\giga\hertz}$ window centered on the inverted resonance maximum to reduce the influence of wavelength-dependent oscillations in the grating-coupler transmission background on the fitted resonance center. A non-linear least-squares minimization routine implemented using \texttt{lmfit} Python library for nonlinear least-squares fitting returns the fitted center frequency $\hat f_0$, which we take as the resonance-frequency estimate for that scan. The routine also returns the scaled standard error of the fitted center, $\sigma_{\hat f_0}$, based on the covariance matrix and the reduced chi-square of the Fano fit, $\chi_{\nu,\mathrm{Fano}}^2$, with typical values of $\sigma_{\hat f_0}\approx$~\SI{1}{\mega\hertz}. 

\subsection{Offset-sideband locking interrogation}\label{subsec:locking}
\begin{figure}[!t]
    \centering
    \includegraphics[width=\linewidth]{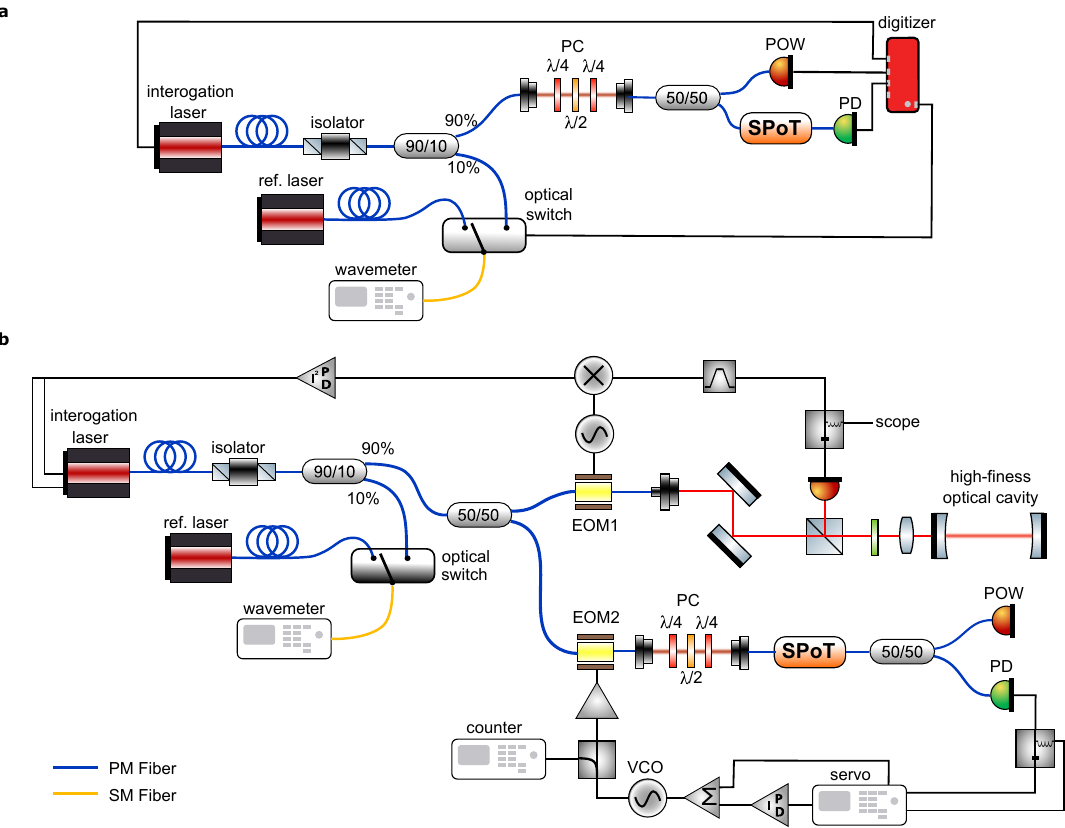}
    \refstepcounter{extfig}
    \label{fig:readouts}
    \caption*{
       \textbf{Extended Data Fig.\,\theextfig~|~Optical schematics for the two independent SPoT interrogation systems.}
       \textbf{a.}~Resonance peak scanning interrogation readout. 
       \textbf{b}.~Offset-sideband locking interrogation readout. PC - polarization controller, POW - power meter, PD - photodiode, EOM1/EOM2 - electro-optic modulators, and VCO - voltage controlled oscillator.
      }
 
\end{figure}

The offset‑sideband locking system provides a continuous, real‑time measurement of temperature by locking a frequency‑shifted sideband of a cavity‑stabilized laser to the SPoT resonance. A schematic of related measurement setup is shown in Extended~Data~Fig.\,\ref{fig:readouts}b. The interrogation laser is first phase-modulated using an electro-optic modulator (EOM1, Extended\,Data\,Fig.\,\ref{fig:readouts}b) and the laser carrier frequency $f_c$ is locked to an optical mode of a miniature high‑finesse optical cavity (Finesse $\approx$~591,000, 40~kHz cavity linewidth) using the Pound–Drever–Hall (PDH) technique \cite{black_introduction_2001}. The reference cavity provides sub‑kilohertz short‑term frequency stability and a drift‑free reference over the timescales relevant to SPoT interrogation. Because the cavity is assembled under vacuum, it remains stable without active pumping and supports future implementations in portable, field-deployable configurations \cite{liu_ultrastable_2024}.
Light from the cavity-stabilized laser is subsequently sent to a second broadband, low-$V_\pi$ electro-optic modulator (EOM2, Extended\,Data\,Fig.\,\ref{fig:readouts}b) driven by a voltage-controlled oscillator (VCO) at a microwave frequency, $f_1$, generating optical sidebands centered at $f_c\pm~f_1$. The upper sideband is tuned near the SPoT resonance and used as the locking signal, similar to approaches described in Ref.~\cite{thorpe_laser_2008}. We evaluated several PDH-based schemes for locking directly to the SPoT resonance (\cite{wang_high-resolution_2023}). However, its relatively broad linewidth ($2\gamma_F\approx$~\SI{750}{\mega\hertz}) necessitated modulation and detection bandwidths of several hundred megahertz, which proved challenging with the low input optical power levels ($P_{\mathrm{in}}\approx$~\SI{250}{\nano\watt}) selected to minimize self-heating effects. These considerations motivated the use of a dither-based electronic sideband locking scheme employing a high-sensitivity, \SI{50}{\kilo\hertz} bandwidth detector. Here, a digital servo applies a sinusoidal voltage dither at frequency $f_2$ to the VCO tuning input and demodulates the transmitted SPoT signal at the same frequency. The resulting error signal is approximately proportional to the first derivative of the SPoT resonance lineshape. The servo uses this error signal to adjust the mean VCO frequency $f_1$ and keep the upper sideband centered on the SPoT resonance.

The SPoT resonance frequency is obtained as $f_0 = f_c + f_1$, where the offset $f_1$ is measured with a frequency counter referenced to a \SI{10}{\mega\hertz} Rb clock. The counter provides sub-hertz resolution at a \SI{1}{\second} gate time. Time‑series data are acquired at a base sampling interval of \SI{0.01}{\second}, enabling Allan‑deviation analysis of the locked system (Extended Data Fig.\,\ref{fig:OL_adev_powerdep}a). The absolute frequency of the cavity-stabilized light is periodically referenced using a wavemeter calibrated to an additional acetylene-stabilized laser. 

\subsection{Performance testing}\label{subsec:test}
The packaged SPoT and a NIST-calibrated standard platinum resistance thermometer (SPRT) were characterized simultaneously in a stirred, distilled-water calibration bath. To protect the delicate optical fibers from mechanical damage, the SPoT capsule was placed inside a slip-fit glass protection tube filled with argon gas. Although the capsule itself is suitable for direct liquid immersion, the protection tube provided a mechanically robust configuration while maintaining sufficient thermal contact with the bath and preventing condensation. The SPoT-containing tube and the SPRT were positioned approximately \SI{2}{\centi\meter} apart and immersed to the same depth.

The bath was cycled through nine temperature setpoints from \SIrange{10}{90}{\celsius} in approximately \SI{10}{\degreeCelsius} increments. The exact temperature setpoints were selected such that the target SPoT resonance near a resonance of the high-finesse optical cavity used to stabilize the interrogation laser for offset-sideband locking. The bath temperature was increased from the lowest to the highest measured setpoint and then decreased to evaluate possible hysteresis.

The SPoT and SPRT were measured simultaneously at each stabilized setpoint. We refer to each continuous measurement period at a fixed bath setpoint as a trial. Each trial included one resonance-scanning run and two or more offset-sideband locking runs. An offset-locking run contained 5000 SPoT frequency measurements acquired over \SI{26.5}{\minute}, whereas a resonance-scanning run consisted of 160 resonance scans acquired over approximately \SI{17.5}{\hour}. Each temperature setpoint was measured in at least two trials, with additional trials collected at selected setpoints.

The short-term temperature stability of the bath, characterized by the Allan deviation of the SPRT measurements at an averaging time of $\tau=$~\SI{96}{\second}, corresponding to the duration of a resonance scan, remained within \SI{0.82}{\milli\kelvin} throughout the study. 

The reference SPRT was recorded continuously during each trial using a NIST-calibrated, temperature-controlled reference resistor and a precision metrology resistance ratio bridge, which recorded one resistance ratio every \SI{3}{\second}. The measured resistance ratios were converted to ITS-90 temperatures in post-processing using the SPRT calibration coefficients. These SPRT temperature measurements contribute a standard uncertainty ($k=1$) of $u_{\mathrm{c,SPRT}}\approx$~\SI{0.82}{\milli\kelvin}. The complete uncertainty analysis is presented in Sec.~\ref{subsec:errors}.

\subsection{Data processing}\label{subsec:methods_data_processing}

Data from the two interrogation methods are treated as two separate, independent datasets, where each set is used to generate a frequency--temperature calibration function. Within each set, the data are organized hierarchically by temperature group, trial, and run. A temperature group corresponds to one nominal bath setpoint and contains all trials collected at that setpoint over the four-month measurement period. A trial denotes a  set of measurement runs collected at a fixed bath setpoint before the bath temperature was changed to a new setpoint. Each trial included one resonance peak scanning run and two or more offset-sideband locking runs. A run denotes a continuous measurement record for a single interrogation method: for offset-sideband locking, a run is a \SI{26.5}{\minute} record of consecutively-sampled lock frequency data; for resonance scanning, a run is the \SI{17.5}{\hour} sequence of repeated resonance scans collected during the corresponding trial.

For each interrogation method, the calibration function is computed by fitting a quartic polynomial to the run-averaged SPoT resonance frequency and SPRT temperature data. Comparison of cubic, quartic, and fifth-order fits showed that the quartic substantially reduced the residual temperature deviations relative to the cubic, while the fifth-order polynomial provided only a modest further improvement. The quartic was therefore selected to describe the observed temperature dependence with limited model complexity. Each fitted point corresponds to a run-mean frequency--temperature pair for each measurement run. The fit is performed using weighted least squares. Because the number and quality of runs vary across the datasets, each run is assigned an effective weight to account for differences in run-level frequency stability, uneven sampling across temperature groups, and run-level outliers.

The effective weight is constructed in three steps: 
(i) a base inverse-variance weight from the run-level frequency uncertainty, 
(ii) a temperature-group equalization factor, and 
(iii) a robust outlier down-weighting factor.

Let $m \in \{\mathrm{scan},\mathrm{lock}\}$ index the interrogation method, and let $r$ index a measurement run within method $m$. The temperature group associated with run $r$ is denoted by $g(r)$. For each run, the mean SPoT resonance frequency and mean SPRT temperature are denoted by $\bar f_{0,m,r}$ and $\bar T_{m,r}$, respectively. For each interrogation method, the calibration function is represented by a quartic polynomial,
\begin{equation}
    f_m(T)=a_{0,m}+a_{1,m}T+a_{2,m}T^2+a_{3,m}T^3+a_{4,m}T^4,
    \qquad m \in \{\mathrm{scan},\mathrm{lock}\}.
    \label{eq:method-calibration}
\end{equation}

The effective inverse-variance weight used in the fit is written as
\begin{equation}
    I_{\mathrm{eff},m,r}=I_{m,r} G_{m,r} O_{m,r} .
    \label{eq:effective-weight}
\end{equation}
Here, $I_{m,r}$ is the base inverse-variance weight, $G_{m,r}$ is the temperature-group equalization factor, and $O_{m,r}$ is the outlier down-weighting factor. For each method, the calibration function is obtained by minimizing

\begin{equation}
    Q^2_{\mathrm{fit},m} =
    \sum_{r \in m} I_{\mathrm{eff},m,r}
    \left[\bar f_{0,m,r}
    - f_m(\bar T_{m,r}) \right]^2 .
    \label{eq:weighted-objective}
\end{equation}

We define the weighted fit objective $Q_{\mathrm{fit}}$ as the effective-weighted sum of squared residuals. For compactness, the method index is omitted where the meaning is clear. The fitted coefficients and fit statistics for both interrogation methods are reported in  Tab.\,\ref{tab:sensitivity}. The three factors in $I_{\mathrm{eff},m,r}$ are defined below. The weighting framework is applied separately to each interrogation method, so $I_{m,r}$, $G_{m,r}$, and $O_{m,r}$ are evaluated within the corresponding method-specific dataset.

\subsubsection{Base inverse-variance weight}
The base inverse-variance weight, $I_r$, accounts for the statistical spread of the frequency samples within each run. Because the offset-sideband locking and resonance scanning data have different time-domain structures and noise characteristics, we define $I_r$ separately for the two measurement methods.

\paragraph{Offset-sideband locking $I_{\mathrm{lock},r}$}
In the offset-sideband locking data, several thousand optical samples are collected over a period of $\approx$~\SI{26.5}{\minute}, however, non-Gaussian outliers in these data sets could dominate an ordinary variance estimate. We therefore compute the median absolute deviation (MAD) for each run as a robust estimate of the frequency instability over the sampled interval. For a set of values $X$, the MAD is defined as
\begin{equation}
    \operatorname{MAD}(X) = \operatorname{median}\!\left(\left|X_s-\operatorname{median}(X)\right|\right).
\end{equation}
For normally-distributed fluctuations, $1.4826\,\mathrm{MAD}(X)$ gives a standard-deviation-equivalent measure of dispersion \cite{rousseeuw_alternatives_1993}. Let $j$ index individual optical samples within each offset-locking run $r$, so that the SPoT resonance-frequency samples are written as $f_{0,r,j}$, or more compactly as $\{f_0\}_r$. The Gaussian-equivalent frequency spread for each run is then
\begin{equation}
    \hat{\sigma}_{f_0,r} = 1.4826\,\operatorname{MAD}\!\left(\{f_0\}_r\right),
    \label{eq:gaussian-equiv}
\end{equation}
Because the continuous offset-locking record includes bath-driven, time-correlated frequency fluctuations, this within-run spread is used directly as a run-level frequency uncertainty scale without dividing by the number of samples. This choice is consistent with the offset-lock Allan deviation, which reaches a minimum near \SI{10}{\second} before increasing at longer averaging times as environmental fluctuations dominate (Fig.\,\ref{fig:OL_adev_powerdep}). The corresponding base inverse-variance weight is
\begin{equation}
    I_{\mathrm{lock},r} = \frac{1}{\hat{\sigma}_{f_0,r}^2}.
    \label{equation:lock-base-ivar}
\end{equation}

\paragraph{Resonance scanning $I_{\mathrm{scan},r}$}
In the resonance peak scanning data, each run $r$ consists of 160 scans, indexed $s$, collected over a period of $\approx$~\SI{17.5}{\hour}. Each scan is recorded over a period of $\approx$~\SI{1.6}{\minute} and yields a single fitted center frequency, $\hat f_{0,s}$, which is taken as the resonance-frequency estimate for the scan. The scaled standard error for each fitted center frequency $\sigma_{\hat{f}_0,s}$ provides a scan-level frequency deviation estimate. The continuously recorded SPRT data are used to calculate a mean temperature, $\bar{T_s}$, and standard deviation, $\hat{\sigma}_{T,s}$, for each scan. The temperature error is converted to a frequency-equivalent error using the first‑order approximation, $df_0/dT \approx a_1$, where $a_1 \approx ~$\SI{-9.28}{\mega\hertz\per\milli\kelvin} is the resonance scanning linear temperature coefficient from Tab.\,\ref{tab:sensitivity}. The combined scan‑level variance is then
\begin{equation}
    \sigma^2_{\mathrm{eff},s} = \sigma^2_{\hat{f}_0,s} + \left(a_1\,\sigma_{T,s}\right)^2.
\end{equation}



\noindent The run-level variance used to construct the base weight is defined as the mean of the scan-level variances,
\begin{equation}
    \sigma^2_{\mathrm{eff},r} = \frac{1}{\lvert \mathcal{S}_r\rvert} \sum_{s\in r} \sigma^2_{\mathrm{eff},s},
\end{equation}
where we define $\lvert \mathcal{S}_r\rvert$ as the number of scans $s$ in run $r$ (generally 160). This quantity characterizes the typical scan-level uncertainty during the run, without applying a $1/\sqrt{\lvert\mathcal S_r\rvert}$ reduction that would assume independent averaging of the scan-level fluctuations. The base inverse-variance weight is then


\begin{equation}
    I_{\mathrm{scan},r} = \frac{1}{\sigma^2_{\mathrm{eff},r}}.
    \label{equation:scan-base-ivar}
\end{equation}

\subsubsection{Temperature group equalization factor}
The temperature-group equalization factor, $G_r$, accounts for variation in the number of runs collected at different temperature setpoints, and is applied identically to both offset locking and resonance scanning data. This factor prevents temperature groups with more runs from contributing more strongly to the quartic fit solely because they were sampled more densely, while preserving the inverse-variance weighting associated with run-level frequency stability. Let $\lvert \mathcal{R}_g \rvert$ denote the number of runs in group $g$, $\lvert \mathcal{G} \rvert$ the total number of groups, and $\lvert \mathcal{R} \rvert$ the total number of runs. The mean runs per temperature group is therefore $\lvert \mathcal{R} \rvert / \lvert \mathcal{G} \rvert$. The temperature group equalization factor assigned to run $r$ is then

\begin{equation}
    G_r = \frac{\lvert \mathcal{R} \rvert / \lvert \mathcal{G} \rvert}{\lvert \mathcal{R}_{g(r)} \rvert},
    \label{eq:lock-group-equalization}
\end{equation}
where $g(r)$ denotes the temperature group containing run $r$. All runs within a given temperature group receive the same equalization factor.

\subsubsection{Robust outlier down-weighting factor}

The robust outlier down-weighting factor, $O_r$, reduces the influence of runs whose mean resonance frequency deviates substantially from the center of its corresponding temperature group. To quantify this deviation, we first consider the conventional z-score, also called a standard score,

\begin{equation}
    z_i = \frac{X_i-\bar {X}}{\sigma}
    \label{eq:z-score}
\end{equation}
where $X_i$ is an observed value, $\bar{X}$ is the population mean, and $\sigma$ is the population standard deviation. A z-score $z_i=0$ indicates that the observation equals the population mean, whereas $z_i = 1$ indicates that it lies one standard deviation above the population mean \cite{mendenhall_statistics_2006}. When a dataset contains atypical observations that cannot be assumed to be erroneous, robust modifications to the z-score can be used to accommodate them while avoiding undue influence on the analysis \cite{noauthor_nistsematech_nodate}. 

Because the present work represents the first rigorous evaluation and calibration equation determination for a SPoT device using parallel interrogation systems, the dataset is expected to contain measurement runs of varying quality. Furthermore, the run-mean resonance frequencies cannot be assumed $a \,\, priori$ to be normally distributed. We therefore define a modified z-score, $z_{m,r}$ that expresses the absolute distance of the mean resonance frequency for run $r$ from the center of its temperature group in units of an appropriate robust frequency spread estimate. Larger values of $z_{m,r}$ indicate runs that are less consistent with the other runs in the same temperature group. Rather than completely discarding runs above a fixed threshhold, we apply a continuous down-weighting function that gradually reduces the influence of runs with larger deviations. 

\paragraph{Offset-sideband locking  $z_{\mathrm{lock},r}$}
For the offset-sideband locking measurements, we compute a modified z-score, $z_{\mathrm{lock},r}$, following the general robust standardization approach described in Ref.~ \cite{iglewicz_how_1993}. The center of each temperature group is estimated from the median of its run-mean resonance frequencies,

\begin{equation}
    \tilde{f}_{0,g} = \operatorname{median}_{r \in g} \left(\bar f_{0,r}\right).
    \label{eq:group-center}
\end{equation}

The group median $\tilde{f}_{0,g}$ is less sensitive to atypical runs than the corresponding group mean and is suitable for the offset lock data, in which each temperature group contains approximately 5 to 15 runs. Recalling Eq.~\ref{eq:gaussian-equiv}, we use the Gaussian-equivalent within-group spread as
\begin{equation}
    \hat{\sigma}_{f_0,g} = 1.4826\,\operatorname{MAD}_{r \in g} \left(\bar f_{0,r}\right),
\end{equation}
which provides a robust alternative to the conventional standard deviation. The deviation of each run from the center of its temperature group is
\begin{equation}
    d_r = \bar f_{0,r} - \tilde{f}_{0,g(r)}.
    \label{eq:run-center-deviation}
\end{equation}
where $g(r)$ denotes the temperature group containing run $r$. The corresponding modified z-score is
\begin{equation}
    z_{\mathrm{lock},r} = \frac{\left|d_r\right|}{\hat{\sigma}_{f_0,g(r)}}.
\label{eq:lock-modified-zscore}
\end{equation}
Thus, $z_{\mathrm{lock},r} < 1$ indicates a run mean lies within one robust, Gaussian-equivalent spread estimate of the group center.

\paragraph{Resonance peak scanning $z_{\mathrm{scan},r}$}

The resonance peak scanning dataset contains approximately 2 to 4 runs per temperature group, making a separate group-level MAD poorly determined. For example, in a group containing only two runs, the median lies midway between the two run means, so the two runs necessarily have equal absolute deviations from the median regardless of the separation between them. A group-specific robust scale therefore cannot distinguish between the runs or reliably characterize whether their separation is unusually large. 

We instead estimate a common robust scale by pooling the run eviations after removing the temperature-dependent group centers. As in Eq.~\ref{eq:run-center-deviation}, the center of each group is defined as the median of its run means, and $d_r$ is the deviation of run $r$ from that center. Pooling these deviations across all temperature groups gives the set $\{d_r\}_r$.The Gaussian-equivalent pooled robust scale is then

\begin{equation}
    \hat{\sigma}_{\mathrm{pool}} = 1.4826\,\operatorname{MAD}(\{d_r\}).
\end{equation}

This quantity estimates the typical run-to-group-center deviation across the complete resonance-scanning dataset after the temperature-dependent resonance frequency has been removed. The resonance scanning modified z-score is therefore 

\begin{equation}
    z_{\mathrm{scan},r} = \frac{\lvert d_r \rvert}{\hat{\sigma}_{\mathrm{pool}}}
    \label{eq:scan-modified-zscore}
\end{equation}

\paragraph{Outlier penalties derived from $z_{m,r}$}

Using $z_{m,r}$, where $m \in \{\mathrm{scan},\mathrm{lock}\}$, as a measure of each run's absolute deviation from its group center relative to the applicable robust scale, we define the outlier factor $O_r$ using the weight function from Huber’s robust location estimation method \cite{Huber1964}. In conventional Huber regression, the weights are calculated from standardized model residuals and updated iteratively as part of the fitting procedure. In the present analysis, the same piecewise weight function is instead applied once to each independently-determined run-level score $z_{m,r}$:

\begin{equation}
O_r =
\begin{cases}
1, & z_{m,r} \le c, \\[4pt]
\dfrac{c}{z_{m,r}}, & z_{m,r} > c,
\end{cases}
\label{eq:huber_outlier_factor}
\end{equation}
where $c$ is the threshold value above which down-weighting begins. We use $c=1$, such that runs with $z_{m,r} \le 1$ retain their full weight, whereas runs with $z_{m,r} > 1$ are gradually down-weighted in proporation to $1/z_{m,r}$. Thus, $O_r$ reduces the influence of runs whose mean resonance frequencies are atypical relative to the other runs in their temperature group while preserving their contribution to the fit.

Together, the three weighting factors define the effective inverse-variance weight $I_{\mathrm{eff},r}=I_rG_rO_r$ used in Eq.~\ref{eq:weighted-objective}. Because $I_{\mathrm{eff},r}$ multiplies the squared residual in the weighted least-squares objective, the corresponding multiplicative weight applied to each residual is $W_r=\sqrt{I_{\mathrm{eff},r}}$. The polynomial coefficients were obtained by weighted least-squares fitting using the residual weights $W_r$. The coefficient standard uncertainties reported in Tab.\,\ref{tab:sensitivity} were calculated from the diagonal elements of the fitted coefficient covariance matrix.

\subsubsection{Goodness of fit}

The weighted fit objective $Q^2_{\mathrm{fit}}$ defined in Eq.~\ref{eq:weighted-objective} depends strongly on the effective fitting weights, which include the run-level inverse variance, group-balancing, and robust outlier down-weighting factors. Because the group-balancing and robust factors do not represent physical variance contributions, $Q_{\mathrm{fit},m}$ is not interpreted as a chi-square statistic and is not expected to approach the number of degrees of freedom. The run-level inverse-variance term primarily characterizes within-run precision and may not fully represent additional between-run variability, such as offsets associated with repeated lock acquisition or longer-term changes in the interrogation system.

For reporting goodness of fit, an uncertainty-normalized reduced chi-square is therefore calculated separately from the effective fitting weights and reported in Tab.\,\ref{tab:sensitivity} as $\chi^2_{\nu,m,\mathrm{GOF}}$. For each interrogation method $m\in\{\mathrm{scan},\mathrm{lock}\}$, the combined standard uncertainty is converted to frequency units according to
\begin{equation}
    u_{f,m}
    =
    u_{T,m}
    \left|\frac{df_m}{dT}\right|_{\mathrm{rep}},
\end{equation}
where $u_{T,m}$ is the combined standard uncertainty for interrogation method $m$, and $\left|df_m/dT\right|_{\mathrm{rep}}$ is a representative temperature sensitivity of the corresponding calibration function. The goodness-of-fit reduced chi-square is then

\begin{equation}
    \chi^2_{\nu,m,\mathrm{GOF}}
    =
    \frac{1}{N_m-k}
    \sum_{r=1}^{N_m}
    \left[
    \frac{
    \bar f_{0,m,r} - f_m(\bar T_{m,r})
    }{
    u_{f,m}
    }
    \right]^2 ,
    \label{eq:reduced-chisq-gof}
\end{equation}
where $N_m$ is the number of fitted run-mean frequency--temperature pairs for method $m$, $r$ indexes runs within that method, and $k=5$ is the number of quartic coefficients. This statistic provides an approximate comparison between the observed calibration residuals and the reported calibration-level uncertainty scale.

\subsubsection{Comparison of the scanning and locking calibration functions}
\label{subsubsec:cal-eqn-comparison}

We compare the resonance-scanning and offset-lock calibration functions over the measured temperature range of \SIrange{10.05441}{92.30179}{\degreeCelsius} to assess the agreement between the interrogation methods. We examine their absolute frequency separation to assess consistency in absolute temperature determination, and the difference in their derivatives to assess their agreement in resolving relative temperature changes. 

\begin{figure}[!t]
    \centering
    \includegraphics{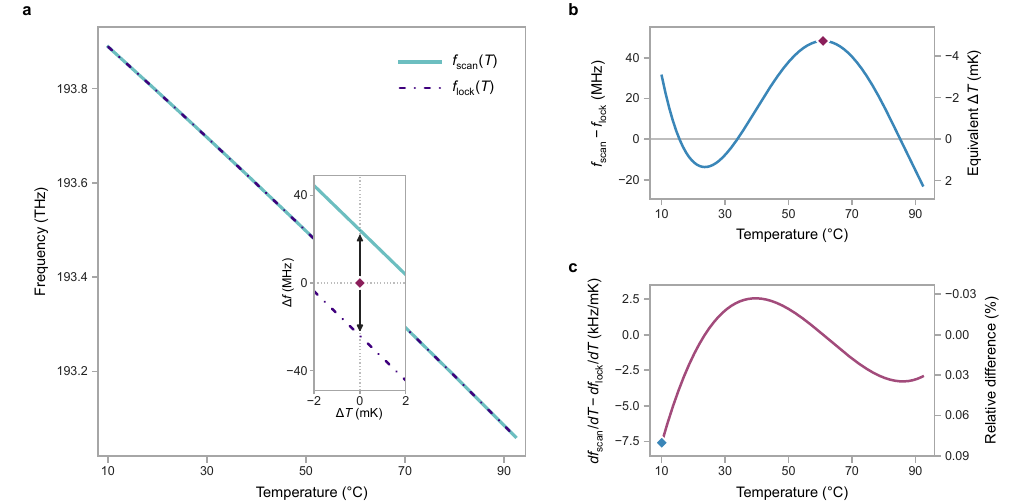}
    \refstepcounter{extfig}
    \label{fig:local-differences}
    \caption*{
    \textbf{Extended Data Fig.\,\theextfig~|~Comparison of the resonance-scanning and offset-lock calibration functions.}
    \textbf{a} Resonance-scanning $f_{\mathrm{scan}}(T)$ (solid teal) and offset-sideband-locking $f_{\mathrm{lock}}(T)$ (dashed purple) calibration functions over the measured range of \SIrange{10.05441}{92.30179}{\degreeCelsius}. The inset shows their local separation near \SI{60.9}{\degreeCelsius} (red diamond), where the frequency difference reaches its maximum of \SI{48.3}{\mega\hertz}, equivalent to \SI{-4.74}{\milli\kelvin}.
    \textbf{b} Frequency separation, $\Delta f = f_{\mathrm{scan}}(T)-f_{\mathrm{lock}}(T)$, versus temperature. The red diamond marks the maximum separation.
    \textbf{c} Local responsivity difference, $df_{\mathrm{scan}}(T)/dT-df_{\mathrm{lock}}(T)/dT$, versus temperature. The largest difference in magnitude is \SI{-7.64}{\kilo\hertz\per\milli\kelvin} at \SI{10.05441}{\degreeCelsius} (blue diamond), corresponding to a symmetric relative responsivity difference of 0.08\%. The secondary axes in \textbf{b} and \textbf{c} show approximate temperature-equivalent separation and relative responsivity difference, respectively, using fixed conversions based on the mean responsivity of the two functions at each panel's marked temperature.
    }
\end{figure}

The two calibration functions are plotted in (Extended Data Fig.\,\ref{fig:local-differences})a, with an inset showing their local separation over a $\pm$\SI{2}{\milli\kelvin} interval around $T_S =$~\SI{60.9}{\degreeCelsius} (red diamond), where the frequency difference reaches its maximum of \SI{48.3}{\mega\hertz}, equivalent to \SI{-4.74}{\milli\kelvin}. Extended Data Fig.\,\ref{fig:local-differences}b shows the smoothly-varying frequency separation of the two functions, $\Delta f(T)=f_{\mathrm{scan}}(T)-f_{\mathrm{lock}}(T)$ over the measured range, with the largest magnitude difference point indicated (red diamond). The frequency separation is converted to a temperature-equivalent difference,

\begin{equation}
    \Delta T_{\mathrm{eq}}(T) = \frac{\Delta f(T)}
    {\frac{1}{2}\left(\frac{df_{\mathrm{scan}}}{dT}
    +\frac{df_{\mathrm{lock}}}{dT}\right)}.
\end{equation}
This expression is used to provide the approximate temperature-equivalent difference scale over the range reported on the secondary y-axis, using a fixed conversion with the denominator evaluated at $T=T_S$.

The local responsivity at temperature $T_0$ for each interrogation method is calculated from the analytical derivative of its quartic calibration function,

\begin{equation}
R_m(T_0)
=
\left.
\frac{\mathrm{d}f_m}{\mathrm{d}T}
\right|_{T=T_0}.
\end{equation}
The difference in responsivities, $\Delta R(T) = R_{\mathrm{scan}}(T)-R_{\mathrm{lock}}(T)$, is plotted over the measurement range in (Extended Data Fig.~\ref{fig:local-differences})c. The largest magnitude difference $\lvert \Delta R(T) \rvert_{\mathrm{max}} = $~\SI{-7.59}{\kilo\hertz\per\milli\kelvin} occurs at $T_R=$~\SI{10.05441}{\degreeCelsius} (blue diamond). To better quantify the agreement between functions, we compute the symmetric relative responsivity difference,
\begin{equation}
\Delta R_{\mathrm{rel}} (T) = \frac{\Delta R (T)}{\frac{1}{2}(R_{\mathrm{scan}}(T)+R_{\mathrm{lock}}(T))}.
\end{equation}
Expressed as a percentage, the maximum $\Delta R_{\mathrm{rel}}(T_{R}) = 0.08\%$. Thus, for a temperature change of \SI{1}{\milli\kelvin}, the two functions report the same relative temperature change to within \SI{0.8}{\micro\kelvin} or less over the measured range. 

Data processing, statistical analysis, and weighted least-squares fitting were performed in Python using \texttt{NumPy}, \texttt{SciPy}, and \texttt{pandas} libraries.

\subsection{Measurement uncertainty components}
This section details the individual uncertainty contributions that enter the SPoT calibration function determination. These components arise from the reference temperature measurement system, the temperature environment, setup‑induced thermal effects, and frequency measurement processes. All values reported here are standard uncertainties ($k=1$).

\subsubsection{Reference temperature measurement system}
The NIST-calibrated SPRT used to monitor liquid bath temperature and provide an SI-traceable reference temperature contributes a combined standard uncertainty, $u_{\mathrm{c,SPRT}}=$\SI{0.82}{\milli\kelvin} to the SPoT $f(T)$ determination. This includes a contribution from SPRT calibration, measurement stability characterized by the standard deviation of its measurements at the triple point of water (TPW; $T_{\mathrm{90,TPW}}$ = \SI{0.01}{\degreeCelsius}), and an estimated SPRT drift contribution over the 4-month study. The SPRT resistance at the TPW, $R_{\mathrm{TPW}}$, was measured immediately before and after the study period of SPoT-SPRT liquid bath comparison measurements. ITS-90 calibration coefficients were used to convert SPRT resistance ratio measurements to traceable temperatures, $T$. However, drift in $R_{\mathrm{TPW}}$ introduces a corresponding TPW propagation error in this conversion, which increases monotonically for temperatures above \SI{0.01}{\degreeCelsius}. Here, the observed change $\Delta T_{\mathrm{TPW}}=$~\SI{1.87}{\milli\kelvin}, results in a propagated error of \SI{0.56}{\milli\kelvin} at \SI{10}{\degreeCelsius} and \SI{0.75}{\milli\kelvin} at \SI{90}{\degreeCelsius}. For simplicity, we take the higher bound as a conservative estimate of the standard uncertainty of this effect. We suspect that the relatively large temperature measurement drift indicated by $\Delta R_{\mathrm{TPW}}$ can be attributed to mechanical strain imparted to the SPRT sensor by the constant liquid stirring and mechanical vibrations in the temperature calibration bath. We further postulate that this drift may explain some of the trial‑to‑trial variation seen in the $f(T)$ residuals in Fig.\,\ref{fig:sensitivity_residuals}.  

\subsubsection{Temperature measurement environment}\label{subsubsec:methods_temp_env_unc}
Uncertainty arising from bath instability is estimated using the maximum overlapping Allan deviation (OADEV) of continuous SPRT measurements evaluated at an integration time $\tau=$~\SI{96}{\second} during the \SI{17.5}{h}-long peak-scanning trials (Extended Data Fig.\,\ref{fig:bath_noise}). Instabilities peak at timescales on the order of \SI{100}{\second}, indicating that this averaging time captures a relevant feature of the thermal environment while remaining long enough for the SPRT to resolve bath-driven fluctuations without fully averaging them out. At longer integration times ($\tau \ge$~\SI{1000}{\second}), the OADEV curves become more scattered and less structured as slow bath drift dominates, reducing the distinction between operational modes. 

While the offset-sideband locking calibration function utilized temperature-frequency data averaged in $\approx$~\SI{1}{\second} bins over \SI{26.5}{\minute} runs, these data are similarly susceptible to \SI{100}{\second} timescale bath fluctuations. We therefore use the maximum \SI{96}{\second} SPRT OADEV as a conservative, representative estimate of bath temperature instability applicable to both interrogation methods, defining $u_{\mathrm{bath}}~\equiv \max \text{OADEV}(\tau)$.

Extended Data Figure\,\ref{fig:bath_noise} shows the bifurcation of bath stability depending on the operational mode, which we label as `noisy' (compressor always on), and `quiet' (feedback-based compressor cycling). The operational mode of the bath is set by a user-adjustable threshold temperature, where setpoints below \SI{40}{\degreeCelsius} corresponded to noisy mode, while setpoints above \SI{40}{\degreeCelsius} correspond to quiet mode. The bath mode threshold temperature was changed once partway through the study to resolve emergent drift at the \SI{40}{\degreeCelsius} setpoint, resulting in a clear divergence in noise performance before and after the change.

Noisy-mode trial instabilities span $u_{\mathrm{bath},n_s}(\tau)=$~\SIrange{0.32}{0.82}{\milli\kelvin}, while quiet-mode values span $u_{\mathrm{bath},q_s}(\tau)=$~\SIrange{0.08}{0.22}{\milli\kelvin}. The upper end of the quiet-mode instability corresponds to setpoints near the water bath's upper operating temperature limit \SI{90}{\degreeCelsius}, where manufacturer-specified instabilities are also larger. Table~\ref{tab:meas_unc_summary} reports the maximum instability for each mode. For simplicity, we use the noisy-mode value as a conservative estimate across all trials, such that $u_{\mathrm{bath}}(\tau) \equiv \max{u_{\mathrm{bath},n_s}(\tau)}=$~\SI{0.82}{\milli\kelvin}, which is used in the combined uncertainty calculations. The quiet-mode value, $\max{u_{\mathrm{bath},q_s}}$ (shown in parentheses), is included for comparison.

The frequency-temperature calibration function residuals shown in Figs.\,\ref{fig:sensitivity_residuals}c,d appear to mirror the SPRT OADEV trends, with trials at setpoints below \SI{40}{\degreeCelsius} and above \SI{90}{\degreeCelsius} showing greater within-trial residual scatter compared to intermediate temperature trials. We note that the bath instability metrics reported here likely represent the interaction of the reference SPRT with the bath along with bath temperature fluctuations, where mechanical vibration induced by compressor cycling and liquid stirring likely contributed to slow drifts in the SPRT resistance, apparent in $\Delta R_{\mathrm{TPW}}$ measured immediately before and after the study period. The exact timeline of this mechanically-induced drift is unknown, but likely gives rise to some of the trial-to-trial variation reflected by the residuals in Figs.\,\ref{fig:sensitivity_residuals}c,d.

\subsubsection{Setup-induced thermal response mismatch}\label{subsubsec:methods_thermal_lag}
We evaluate the setup-induced thermal response mismatch by comparing the peak-to-peak temperature fluctuations measured by SPoT and the SPRT during offset-sideband locking runs with seconds-level sampling (Fig.~\ref{fig:stability}b, Extended Data Fig.~\ref{fig:bath_noise}c). The SPoT response amplitude is reduced by as much as a factor of three relative to the SPRT. This behavior is attributed to differences in immersion conditions, with the SPoT housed in a protective glass tube and the SPRT directly immersed in the bath, resulting in a slower thermal response. The unobserved fraction of the bath fluctuation (2/3) is interpreted as a potential measurement discrepancy and incorporated as an additional uncertainty term equal to $\frac{2}{3}u_{\mathrm{bath}}(\tau)$, with $\tau=$~\SI{96}{\second} as described in Sec.~\ref{subsubsec:methods_temp_env_unc}. A conservative estimate of $u_{\mathrm{bath}}(\tau)$ from the noisier bath operating mode is used to bound this contribution.

\subsubsection{Power dependence of SPoT resonance frequency}\label{subsubsec:powerdependence}
We operated the SPoT at a nominal input power of \SI{250}{\nano\watt} to minimize self-heating effects, which can shift the resonance frequency and distort the lineshape \cite{xu_carrier-induced_2006, carmon_dynamical_2004, dickmann_heat_2021}, introducing measurement error in photonic thermometer. At lower powers, free carriers generated by two-photon and defect-state absorption give rise to free carrier dispersion, reducing the effective refractive index and blue-shifting the resonance \cite{novarese_study_2022}. Free carrier absorption introduces additional loss and contributes indirectly to heating \cite{bogaerts_silicon_2012}. 

At higher, sub-milliwatt-level, input powers, competing nonlinear processes, which depend on the stored intracavity energy, govern microresonator cavity response \cite{dedyulin_practical_2023, janz_measurement_2024, barclay_nonlinear_2005}. The resulting power-dependent refractive index changes produce corresponding nonlinear shifts in the resonance frequency. Furthermore, absorption-induced self-heating increases the refractive index through the thermo-optic effect, while the Kerr nonlinearity provides an additional (smaller) positive index contribution. Together, these effects drive a red shift of the resonance frequency \cite{bogaerts_silicon_2012}. 

To quantify power-dependent frequency shifts in SPoT, we recorded resonance scans over input powers spanning \SI{25}{\nano\watt} to \SI{194}{\micro\watt}, with the device in a liquid bath maintained at \SI{60.6604 \pm 0.0003}{\degreeCelsius}. The maximum input power to the device was set via mechanical attenuator and a voltage-controlled attenuator was used to incrementally adjust the input power, which was monitored continuously via a splitter-coupled power meter as shown in Extended\,Data\,Fig.\,\ref{fig:readouts}. Resonance scans were recorded at each power step, covering three different nominal input power ranges (\SIrange{25}{900}{\nano\watt}, \SIrange{1.1}{8.7}{\micro\watt}, \SIrange{1.6}{194}{\micro\watt}) set by the attenuator and power meter range. Two data sets were collected for each range, corresponding to increasing and decreasing power steps, to capture potential hysteresis. SPoT resonance frequencies were determined as described in Sec.~\ref{subsec:scanning}, then corrected for bath temperature fluctuations using SPRT temperatures and the peak-scanning $f(T)$ sensitivity coefficients in Tab.\,\ref{tab:sensitivity}. 

In Refs.~\cite{dedyulin_practical_2023, janz_measurement_2024}, the authors introduce a phenomenological model for the power-dependent refractive index shift in a silicon microresonator, $\Delta n_{\mathrm {eff}}(P)=AP-R(1-e^{-\gamma P})$. The linear term captures the roughly proportional refractive index increase due to self-heating, and the exponential term describes carrier-related effects that are strong at low powers but can exhibit effective saturation due to trap filling, recombination dynamics, and cavity detuning effects \cite{novarese_study_2022}. 

For a microring resonator, resonance occurs when the optical path length around the ring equals an integer number of wavelengths,
\begin{equation}
    m\lambda_0=n_{\mathrm{eff}}L
\end{equation}
where $m$ is the integer azimuthal mode number, $\lambda_0$ is the unperturbed resonance wavelength, $n_{\mathrm{eff}}$ is the effective modal index, and $L$ is the ring circumference. A power-dependent perturbation to the effective index shifts the wavelength required to satisfy this condition. Accounting for waveguide dispersion via the group index \cite{bogaerts_silicon_2012},
\begin{equation}
    n_g = n_{\mathrm {eff}}-\lambda_0\frac{dn_{\mathrm{eff}}}{d\lambda}
\end{equation}
a small effective-index change $\Delta n_{\mathrm{eff}}$ produces the first-order resonance wavelength shift 
\begin{equation}
  \Delta\lambda\approx(\lambda_0/n_g)\Delta n_{\mathrm{eff}}.  
\end{equation}
Using $f=c/\lambda$, the corresponding a resonance frequency shift is
\begin{equation}
\Delta f\approx-\frac{f_0}{n_g}\Delta n_{\mathrm{eff}}
\end{equation}

Following the approach in \cite{dedyulin_practical_2023, janz_measurement_2024}, we model the SPoT resonance frequency shift as a function of input fiber launch power $P$:
   
\begin{equation}
    \Delta f = k_{\mathrm{th}}P + k_{\mathrm{fc}}(1-e^{-\gamma P}), \label{eq:powerdep}
\end{equation} 
where $k_{\mathrm{th}}$ describes the linear thermo-optic contribution, $k_{\mathrm{fc}}$ represents the amplitude of the saturating carrier-induced contribution, and $\gamma$ sets the saturation power $P_{\mathrm{sat}} = 1/\gamma$. 

\begin{figure}[!t]
    \centering
    \includegraphics{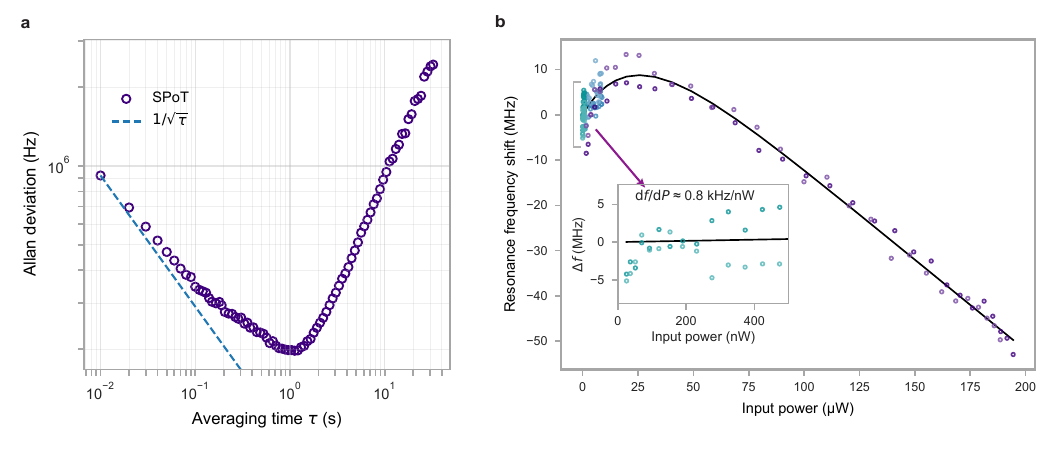}
    \refstepcounter{extfig}
    \label{fig:OL_adev_powerdep}
    \caption*{
    \textbf{Extended Data Fig.\,\theextfig~|~Allan deviation of the offset-sideband locking SPoT resonance measurement, and SPoT optical-power dependence.}
    \textbf{a.} Allan deviation of the SPoT resonance frequency measured using offset-sideband locking method in a liquid bath at $\approx$ \SI{20}{\celsius}. 
    The base sampling interval is $\tau_0 = \SI{0.01}{\second}$. The minimum deviation of \SI{0.2}{\mega\hertz} at $\tau = \SI{1}{\second}$ corresponds to $\approx$~\SI{0.02}{\milli\kelvin}. The upturn at averaging times  >~\SI{1}{s} is attributed to bath instability.
    \textbf{b.} SPoT resonance-frequency dependence on input optical power, measured over \SI{25}{\nano\watt} to \SI{194}{\micro\watt}. Marker color families indicate different test power ranges, with the darker (lighter) shade indicating descending (ascending) input powers. The black curve shows the fitted power dependence model given in Eq.~\ref{eq:powerdep}. The inset highlights the low-power region relevant to this work ($\approx$~\SI{250}{\nano\watt}), where self-heating effects are negligible. The weak power dependence in this regime contributes only a \SI{0.01}{\milli\kelvin} standard uncertainty to the overall frequency measurement budget.
    }
\end{figure}

The power dependence model is shown in Extended Data Fig.\,\ref{fig:OL_adev_powerdep}b, where $k_{\mathrm{th}} = \SI{-400.403}{\mega\hertz\per\milli\watt}$, $k_{\mathrm{fc}} = \SI{28.093}{\mega\hertz}$, and $\gamma = \SI{44.067}{\per\milli\watt}$ were optimized by minimizing the least-squares residuals. The saturating power is $P_{\mathrm{sat}} \approx 1/\gamma = \SI{22.69}{\micro\watt}$ and fit $\mathrm{RMSE}=$\SI{2.647}{\mega\hertz}. The zoom inset in Extended Data Fig.\,\ref{fig:OL_adev_powerdep}b covers the typical input power range of \SIrange{150}{400}{\nano\watt} used in the rest of this work. Here we see the the overall measurement variation of $\pm\SI{5}{\mega\hertz}$ far exceeds the power dependence, where the local derivative of Eq.~\ref{eq:powerdep} at \SI{250}{\mega\hertz} is just \SI{0.8}{\kilo\hertz\per\nano\watt}. For a maximum power deviation of \SI{150}{nW}, this corresponds to a conservatively-estimated temperature-equivalent standard uncertainty contribution of \SI{0.01}{\milli\kelvin}, as reported in Tab.\,\ref{tab:meas_unc_summary}.


\subsubsection{Absolute frequency measurement uncertainties} 

Resonance frequencies for both peak-scanning and offset-sideband locking interrogation are determined using wavemeter measurements with \textit{in situ} absolute frequency calibration referenced to an acetylene-stabilized laser (Sec.\,\ref{subsec:interrogation}). This absolute frequency determination contributes a combined $\approx$ \SI{0.6}{\milli\kelvin} standard uncertainty arising from the reference laser stability (\SI{1.1}{\mega\hertz} at \SI{1}{\second}), the absolute frequency determination  accuracy of the reference laser (0.03 ppm from measurements against a fully referenced optical frequency comb), and the wavemeter resolution.

\subsubsection{Resonance fitting error}
The nonlinear least-squares Fano fit routine described in Sec.~\ref{subsec:scanning} outputs a covariance uncertainty of the fitted resonance frequency under the assumption that the residual variance is correctly normalized. However, because the fit is performed on unweighted detector power data, with no normalization of the residuals based on detector noise, the resulting formal covariance uncertainty does not reflect the true measurement noise scale. To account for this, the formal uncertainty is rescaled by the square root of the reduced chi-square, $\sqrt{\chi_\nu^2}$, which estimates the residual variance directly from the data. Across the 4792 scans used to generate $f(T)$, the scaled scan-level Fano peak-center fit uncertainty has a median value of \SI{0.54}{\mega\hertz}, with \SIrange{0.37}{0.91}{\mega\hertz} covering the 5th to 95th percentiles. For simplicity, we adopt a conservative representative value of \SI{1}{\mega\hertz} (equivalent to $\approx$~\SI{0.1}{\milli\kelvin}, reported in Tab.\,\ref{tab:meas_unc_summary}). The fit SNR of 189 reported in Sec.~\ref{subsec:scanning} corresponds to a particularly high-quality scan and is consistent with the sub-MHz center-frequency fit precision observed across the dataset.

\subsubsection{Short-term frequency stability of offset-sideband locked SPoT}
In the offset-sideband locking interrogation method (Sec.~\ref{subsec:locking}), a frequency counter measures the offset between the SPoT resonance and a cavity-stabilized interrogation laser, which is converted to an absolute resonance frequency via in-situ wavemeter calibration. The counter is referenced to a Rb clock, which contributes a negligible uncertainty of \SI{0.5}{\hertz} (\SI{0.05}{\nano\kelvin}). The frequency stability uncertainty describes the propensity of the offset-lock frequency to drift relative to the true offset from the reference cavity resonance.

The frequency stability is characterized by the Allan deviation of the time-series frequency data with a base sampling interval of $\tau_0 = \SI{0.01}{\second}$ (Extended Data Fig.\,\ref{fig:OL_adev_powerdep}a). The minimum of \SI{0.2}{\mega\hertz} at $\tau = \SI{1}{\second}$ is taken a representative estimate of the short-term frequency stability. Increasing Allan deviation at longer averaging times indicates the influence of slower processes, such as environmental drift, which are accounted for in the reference temperature uncertainties.

\subsubsection{Offset-sideband locking noise}
\begin{figure}[!t]
    \centering
    \includegraphics{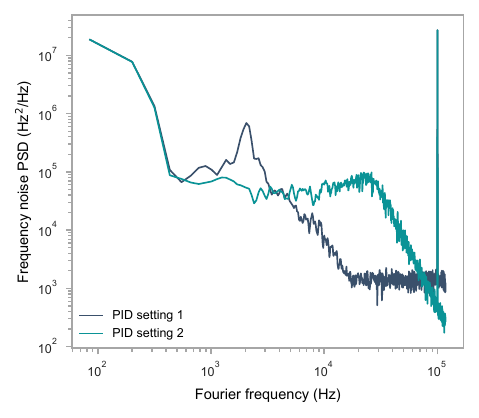}
    \refstepcounter{extfig}
    \label{fig:offsetLock_noise}
    \caption*{
    \textbf{Extended Data Fig.\,\theextfig~|~In-loop frequency-noise power spectral density (PSD) of the offset-sideband-locking interrogation system.}
    Measured in-loop frequency-noise PSD for offset-sideband locking the interrogation laser to the SPoT resonance. Two sets of proportional--integral--derivative (PID) parameters are shown, illustrating how servo tuning influences the noise spectrum. Integration of the PSD yields estimated lock-induced frequency-noise levels of \SIrange[]{16}{20}{\mega\hertz}, which represent the dominant frequency measurement uncertainty for this interrogation method. The coherent peak at \SI{100}{\kilo\hertz} corresponds to the dither modulation frequency used to generate the locking error signal.
    }
\end{figure}

Locking to the relatively broad SPoT resonance adds frequency noise proportional to the resonance linewidth, introducing random noise or jitter around the measured offset frequency. To estimate this contribution, the in-loop frequency noise power spectral density (PSD) was measured for two sets of proportional–integral–derivative (PID) loop parameters (Extended Data Fig. \ref{fig:offsetLock_noise}). The frequency noise PSD is calculated using the slope in the linear region of the error signal, approximately \SI{0.21}{\volt\per\giga\hertz}. Integration over the measured Fourier-frequency range yields an estimated locking-noise contribution of approximately \SI{20}{\mega\hertz}. Liquid bath temperature noise contributions occurring within the in-loop measurement noise estimate mean that we are unable to separately distinguish locking noise contributions (e.g., residual amplitude modulation (RAM), phase modulator drift, or other low-frequency lock-related noise sources) to the measurement. The estimated lock noise value characterizes frequency fluctuations during an established lock. While robust weighting of the calibration data minimizes the effects of potential run-to-run variability on the calibration equations, establishing an uncorrelated uncertainty estimate tied to lock point systematics would require investigation beyond the scope of the present work. 


\subsection*{Data availability}
Data that supports the plots and other findings of this paper are available from the corresponding authors upon reasonable request. 
\subsection*{Code availability}
Not applicable. 

\bibliographystyle{sn-nature}   
\bibliography{sn-bibliography}
\section*{\textsuperscript{\S}Disclaimer}
Certain commercial equipment, instruments, or materials are identified in this paper to specify the experimental procedure adequately. Such identification is not intended to imply recommendation or endorsement by NIST, nor is it intended to imply that the materials or equipment identified are necessarily the best available for the purpose.

\section*{Acknowledgements}
Research was performed in part at the
NIST Center for Nanoscale Science and Technology. P.C. acknowledges support under the Professional Research Experience Program between Johns Hopkins University and NIST/Physical Measurement Laboratory. K.N.Q. acknowledges the support from the U.S. Department of Commerce, National Institute of Standards and Technology, under the financial assistance award 70NANB24H050. This work was conducted under an Interagency Agreement between NIST and the U.S. Air Force Metrology and Calibration Division (AFMETCAL). Authors thank Patrick Egan for the reference laser center wavelength uncertainty measurement and Stephan Eckel for the extensive discussion of the results.

\section*{Declarations}

 \subsection*{Disclaimer}
 This document has not been peer reviewed but has been cleared by NIST for release.

\subsection*{Funding}
Not applicable. 

\subsection*{Competing interests}
N.N.K. is an inventor on U.S. patents US12590842B2 and US10955617B2 related to this work. K.O.D. is an inventor on U.S. patent US10955617B2 related to this work. The remaining authors declare no competing interests.

\subsection*{Author contributions}
N.N.K. conceived the project, designed the experiment, and directed the research. N.N.K. developed the photonic sensor and packaging methodology. CH.S.S.P.K. and N.N.K. developed the fabrication recipes, nanofabricated and packaged the device, and performed sensor characterization. CH.S.S.P.K. conducted preliminary measurements and initial data analysis. K.O.D. and T.Q.B. developed the photonic readout systems; T.Q.B. implemented the resonance peak fitting routine, and K.O.D. developed the data acquisition and large dataset resonance analysis procedure. M.C. carried out the primary measurements; developed and implemented the data-processing, and statistical-analysis of the dataset. F.J.Q. developed the miniature high finesse optical cavity. K.N.Q. calibrated the SPRT and, together with M.C., set up the SPRT measurement system and provided resistance thermometry expertise. A.R. developed the summing amplifier for the locking interrogation. M.C. prepared the manuscript with contributions from C.H.S.S.P.K., K.O.D., T.Q.B., and N.N.K. All authors contributed to discussions and to improving the final version of the work.


\clearpage
\vspace*{0pt}

\clearpage
\vspace*{0pt}

\clearpage
\vspace*{0pt}

\clearpage
\vspace*{0pt}

\clearpage
\vspace*{0pt}

\clearpage
\vspace*{0pt}

\end{document}